\pdfoutput=1
\documentclass[twocolumn]{aastex631}
\usepackage{xfrac}
\usepackage{amsmath,graphicx,hyperref}
\usepackage{multirow}
\usepackage{soul}
\usepackage{longtable}
\usepackage{siunitx}
\usepackage{booktabs}
\usepackage{aas_macros}
\let\SavedAA\AA
\DeclareRobustCommand{\AA}{\ifmmode\text{\SavedAA}\else\SavedAA\fi}

\long\def\nm#1{#1}
\long\def\rev#1{#1}
\long\def\rr#1{#1}

\shorttitle{CUBS XI: Enriched gas beyond the virial radius of a dwarf}
\shortauthors{Mishra et al.}
\accepted{December 7, 2026}

\begin{document}

\title{\rr{The} Cosmic Ultraviolet Baryon Survey (CUBS) XI: Enriched multi-phase gas beyond the virial radius of a $\log M_\star/M_\odot \approx 8.4$ dwarf galaxy at $z=0.57$}

\correspondingauthor{Nishant Mishra}
\email{mishran@umich.edu}
\author[0000-0002-9141-9792]{Nishant Mishra}
\affiliation{Department of Astronomy, University of Michigan, 1085 S. University, Ann Arbor, MI 48109, USA}
\affiliation{The Observatories of the Carnegie Institution for Science, 813 Santa Barbara Street, Pasadena, CA 91101, USA}

\author[0000-0001-9487-8583]{Sean D. Johnson}
\affiliation{Department of Astronomy, University of Michigan, 1085 S. University, Ann Arbor, MI 48109, USA}

\author[0000-0002-8459-5413]{Gwen C. Rudie}
\affiliation{The Observatories of the Carnegie Institution for Science, 813 Santa Barbara Street, Pasadena, CA 91101, USA}

\author[0000-0001-8813-4182]{Hsiao-Wen Chen}
\affiliation{Department of Astronomy \& Astrophysics, The University of Chicago, Chicago, IL 60637, USA}

\author[0000-0002-2941-646X]{Zhijie Qu}
\affiliation{Department of Astronomy, Tsinghua University, Beijing, People's Republic of China}

\author[0000-0002-4900-6628]{Claude-Andr\'e Faucher-Gigu\`ere}
\affiliation{Department of Physics \& Astronomy, Center for Interdisciplinary Exploration and Research in Astrophysics (CIERA), Northwestern University, 1800 Sherman Avenue, Evanston, IL 60201, USA}

\author[0000-0001-5804-1428]{Sebastiano Cantalupo}
\affiliation{Department of Physics, University of Milan Bicocca, Piazza della Scienza 3, I-20126 Milano, Italy}
\affiliation{INAF,  Osservatorio Astronomico di Trieste, Via G. B. Tiepolo 11, 34143 Trieste, Italy}

\author[0000-0002-7541-9565]{Jonathan Stern}
\affiliation{School of Physics and Astronomy, Tel Aviv University, 69978 Tel Aviv, Israel}

\author[0000-0001-7396-3578]{Alexander Beckett}
\affiliation{Aix-Marseille Univ, CNRS, CNES, LAM (Laboratoire d’Astrophysique de Marseille), Marseille, France}

\author[0000-0002-8739-3163]{Mandy C. Chen}
\affiliation{The Observatories of the Carnegie Institution for Science, 813 Santa Barbara Street, Pasadena, CA 91101, USA}
\affiliation{Cahill Center for Astronomy and Astrophysics, California Institute of Technology, Pasadena, CA 91125, USA}

\author[0009-0003-8927-2140]{David DePalma}
\affiliation{MIT–Kavli Institute for Astrophysics and Space Research, 77 Massachusetts Avenue, Cambridge, MA 02139, USA}

\author[0009-0000-0797-7365]{Sayak Dutta}
\affiliation{Department of Astronomy, University of Michigan, 1085 S. University, Ann Arbor, MI 48109, USA}

\author[0000-0003-4427-4831]{Suyash Kumar}
\affiliation{Department of Astronomy \& Astrophysics, The University of Chicago, Chicago, IL 60637, USA}

\author[0000-0002-2662-9363]{Zhuoqi (Will) Liu}
\affiliation{Department of Astronomy, University of Michigan, 1085 S. University, Ann Arbor, MI 48109, USA}

\author[0000-0001-7869-2551]{Fakhri S. Zahedy}
\altaffiliation{Deceased}
\affiliation{Department of Physics, University of North Texas, Denton, TX 76203, USA}

\begin{abstract}

The shallow potential wells of star-forming dwarf galaxies make them sensitive probes of the feedback thought to regulate galaxy growth. \nm{Highly} ionized \ion{O}{6} \nm{absorption, detected out to and beyond the virial radius, accounts for a dominant share of their metal budgets}. The physical conditions of this gas, however, remain poorly constrained. Here, we \rev{study} the enriched CGM of an isolated, star-forming field dwarf at $z=0.5717$ with a stellar mass  $\log M_\star/M_\odot=8.4\pm0.1$ and a star formation rate $\approx0.5$ dex above the star-forming main sequence, probed by a background quasar sightline at \rev{$d_{\rm proj}=93$ kpc}, beyond its virial radius. \nm{Using} quasar spectroscopy from the Cosmic Ultraviolet Baryon Survey (CUBS), we constrain the dwarf's CGM in \ion{H}{1} Lyman-series absorption; intermediate ions \ion{C}{3} and \ion{Si}{4}; and kinematically aligned but more highly-ionized \ion{C}{4}, \nm{\ion{O}{4}}, and \ion{O}{6}, while \ion{C}{2}, \ion{Si}{2}, and \ion{N}{2} are undetected. \rev{No realistic single-phase photoionization solution} reproduces \nm{all} the observed column densities. A cool, photoionized phase ($\log n_{\rm H}/{\rm cm^{-3}}=\rev{-3.20\pm0.47}$, $\log T/{\rm K}\approx\nm{4.3}$) accounts for the \ion{H}{1}, \ion{C}{3}, and \ion{Si}{4} at sub-solar abundances (${\rm [C/H]}=\rev{-1.15^{+0.51}_{-0.36}}$ and ${\rm [\alpha/H]}=\rev{-1.18^{+0.40}_{-0.33}}$)\rev{,} consistent with the ISM of dwarfs of comparable mass. \nm{The \ion{O}{6} and \ion{C}{4} require a separate, more highly-ionized phase, plausibly near the virial temperature and collisionally ionized}. \rev{An \ion{O}{6}-bearing phase in pressure equilibrium with the cool phase must either hold nearly all the oxygen the galaxy has produced or be exposed to a local soft X-ray field; the alternative is a denser phase with continuous heating.}
\end{abstract}

\section{Introduction}
\label{sec:intro}

Dwarf galaxies are thought to be sensitive probes of feedback due to their low halo masses and correspondingly shallow potential wells \nm{\citep[e.g.,][]{DekelSilk86, MacLowFerrara99}}. \nm{Because these potential wells are shallow, even the modest energy and momentum injected by their star formation is theoretically expected to drive enriched gas out of the interstellar medium and into the circumgalactic medium (CGM) \citep[e.g.,][]{MacLowFerrara99, Melioli15, Muratov17, AnglesAlcazar17}, where a large fraction of the metals produced in stars is expected to reside \citep[e.g.,][]{Shen14, Christensen18, Piacitelli25}.}  \nm{Simulations have demonstrated that the choice of feedback prescription significantly affects how far this enrichment extends into the CGM \citep[e.g.,][]{Wiersma11, Suresh15, Mina21, Appleby21, Rey25}, and models calibrated to reproduce the same galaxy properties can still predict substantially different metal distributions \citep[e.g.,][]{Rey25}. How much of that enrichment is retained, and how the retained fraction scales with galaxy mass, remains model-dependent \citep[e.g.,][]{Shen14, Christensen18, Piacitelli25}, and simulations generally underpredict the metal column densities observed in the CGM of dwarfs \citep[e.g.,][]{Li20FIRE, Mina21, Piacitelli26}. The radial extent and physical conditions of circumgalactic metals around dwarf galaxies are therefore sensitive observational discriminants between feedback models.}

\nm{Previous absorption-line studies have shown that the gaseous halos of dwarf galaxies are metal enriched and highly ionized \citep[e.g.,][]{LiangChen14, Bordoloi14, Bordoloi18, Johnson17,  Tchernyshyov22, Zheng23, Mishra24, Qu24CUBSVII, Dutta25}.} \nm{\rev{In the first paper on the dwarf galaxies of the Cosmic Ultraviolet Baryon Survey, hereafter CUBS Dwarfs} \citep{Mishra24}, we measured the absorption-line properties of 91 isolated field dwarf galaxies \rev{at $d_{\rm proj} \lesssim 300$ kpc, corresponding to $\lesssim 3R_{\rm vir}$,} and showed that across the population, low- and intermediate-ionization metal absorption is rare and largely confined to the inner CGM \rev{\citep[$d/R_{\rm vir} < 0.5$, also see][]{LiangChen14, Johnson17, Zheng23, Polzin26}}, whereas highly-ionized \ion{O}{6} is commonly detected within the virial radius and remains prevalent out to 1--2 times the virial radius \citep[also see][]{Qu24CUBSVII, Dutta25}. The kinematic distribution of the \ion{O}{6} indicates that the majority of the absorbing gas is bound to the halo \citep[also see][]{MUSEqUBESOVIKinematicsDutta25}. The outer CGM component is therefore not only \rev{enriched}; it also extends well beyond the virial radius and carries a significant share of the metal budget of these galaxies. Approximately half of the \ion{O}{6}-associated mass in the outer CGM comes from a small subsample of particularly strong absorbers \rev{\citep{Mishra24}}. However, the physical conditions that produce the \ion{O}{6} beyond the virial radius remain uncertain in the CGM of dwarfs\rev{, and some of the \ion{O}{6} attributed to the CGM may arise in the surrounding IGM \citep{Bromberg25}}.}

\rev{Constraining the origin of this gas requires measurements of its density, temperature, and metallicity, which can be compared directly with theoretical expectations for the halos of dwarf galaxies.} \nm{While} \rev{models and} simulations have shown that \nm{the} CGM of dwarf galaxies is expected to be divided into two primary phases, a cool gas ($\sim 10^4 \rm K$) inner CGM, and a warm-hot ($\sim 10^5 \rm K$) outer CGM \rev{\citep[e.g.,][]{Stern16, Stern21, Piacitelli25}}, actual observations of the physical conditions of the CGM around dwarfs remain scarce. However, \nm{the} CGM of more massive systems \nm{across a wide range of redshifts} has been demonstrated to be multiphase \rev{\citep[e.g.,][]{Giroux94, Werk16COSHalos, Tumlinson17, Rudie19KBSS, Zahedy21CUBSIII, Qu22CUBSV, FaucherGiguereOh23, Kumar26a}}. \nm{Establishing the phase structure of an absorber requires sufficient data to constrain a model for the ionization state of the gas. The physical conditions of absorbing gas are inferred by comparing the measured column densities of ions spanning a range of ionization potentials against ionization models, which for a specified radiation field predict the ion fractions as a function of gas density, temperature, and metallicity \rev{\citep[e.g.,][]{BergeronStasinska86, ChenProchaska00, Werk14, Zahedy19COSLRG, Cooper21CUBSIV, Zahedy21CUBSIII, Qu22CUBSV, Sameer24, Kumar24, Kumar26b}}. Such observations, however, are challenging for dwarf galaxies owing to the relative paucity of low/intermediately ionized metal detections and comparatively weak absorption, under-constraining the ionization models \citep{Zahedy21CUBSIII,Johnson26,Fox26}.}

\nm{The metals themselves carry a second, complementary piece of information. Because heavy elements formed through distinct nucleosynthetic channels are released by different stellar populations on different timescales, the overall metallicity and the relative abundances of carbon, nitrogen, and $\alpha$-elements trace which populations enriched the gas, and so connect the metals now in the halo back to the star formation history of the galaxy that produced them (see Section \ref{sec:abundances}).} Measurements of the chemical enrichment of the CGM are most easily obtained for absorbers with strong \ion{H}{1} absorption and corresponding metal ion detections \nm{across} ionization states and chemical enrichment pathways. \nm{Where such measurements exist, the cool-phase metallicity at a fixed halo mass spans nearly three orders of magnitude \citep[e.g.,][]{Pointon19}, and up to two dex in scatter within the same individual halo \citep[e.g.,][]{Zahedy19COSLRG}.} While the chemical enrichment properties of the CGM have been constrained across a wide variety of galactic environments \nm{(e.g., $L_\star$ galaxies, \citealt{Stocke13, Prochaska17COSHalos}; LRGs, \citealt{Zahedy19COSLRG, Berg19RDR}; absorption-selected samples, \citealt{Wotta19CCC2LLS, Zahedy21CUBSIII, Sameer24, Kumar24})}, only three such measurements have been reported for the halos of dwarf galaxies\rev{, all at $d_{\rm proj} < R_{\rm vir}$} \citep{Zahedy21CUBSIII, Johnson26, Fox26}. This paper \nm{presents} the fourth measurement of physical conditions and chemical enrichment in the CGM of dwarf galaxies, and the first measurement in the outer CGM ($>1 R_{\rm vir}$).

\nm{The paper is organized as follows. In Section \ref{sec:data}, we review CUBS observations, including the quasar spectroscopy, galaxy follow-up, and target selection. In Section \ref{sec:methodsec}, we describe the spectral energy distribution (SED) fitting of the galaxy spectrum, Voigt profile fitting methodology of the quasar absorption, and the photoionization model grid specifications. In Section \ref{sec:results}, we describe the inferred dwarf galaxy properties, the column densities inferred from Voigt profile fitting, as well as a multi-part section on the Bayesian ionization modeling of the multiphase gas. Finally, in Section \ref{sec:discussion}, we discuss the inferred metallicity and relative abundances and compare them with other observations in the literature as well as theoretical expectations.}

\rev{Throughout, we adopt a flat $\Lambda$CDM cosmology with $\Omega_{\rm m}=0.3$, $\Omega_\Lambda=0.7$, and $H_0=70\,\rm km\,s^{-1}\,Mpc^{-1}$, and quote abundances relative to solar \citep{Asplund09}. Virial radii are computed from the stellar mass ($\log M_\star / M_\odot \approx 8.4$) using the \citet{Kravtsov18} stellar-to-halo mass relation, which gives $\log M_{\rm h}/{\rm M_\odot} = 10.8$ and $R_{\rm vir}=75$ kpc for this galaxy; we note that this relation is calibrated at $z\approx0$ and applied here at $z=0.5717$.}

\section{Data}
\label{sec:data}

We briefly review the observing strategy for The Cosmic Ultraviolet Baryon Survey (CUBS, \nm{PID=\rev{15163}, PI: Chen}\rev{; \citealt{CUBSI}}) and its sister program, the Circumgalactic Observations of Nuv-shifted Transitions Across Cosmic Time (CONTACT, \nm{PID=17517, PI: Chen}).

\subsection{Quasar Spectroscopy}
\label{sec:survey}

\nm{CUBS and CONTACT} observed 15 NUV bright quasars at $z>0.8$ with  \nm{the G130M and G160M} gratings on the Cosmic Origins Spectrograph (COS) \citep[][]{GreenCOS12} \nm{and the E230M grating on} the Space Telescope Imaging Spectrograph (STIS) \citep[][]{STIS}. This UV spectroscopy enables studies of the circumgalactic medium of foreground galaxies. \nm{COS and STIS cover} $\lambda \approx 1140\rm{\AA}-1840\rm{\AA}$ \nm{and} $\lambda \approx 2000\rm{\AA}-2800\rm{\AA}$ \nm{at spectral resolutions of $\rm FWHM \approx 20 \, km \, s^{-1}$ and $\rm 10 \, km \, s^{-1}$, respectively}. This spectroscopic dataset enables the study of a range of ionic transitions from $0.077<z<0.73$\rev{, the range over which the \ion{O}{6} doublet falls within the COS bandpass,} such as the Lyman-series transitions for \ion{H}{1}, as well as a range of multiphase metal lines including low (e.g. \ion{C}{2}, \ion{Si}{2}), intermediate (e.g. \ion{C}{3}, \ion{Si}{3}) and high (e.g. \ion{C}{4}, \ion{Si}{4}, \ion{O}{6}) ions\nm{, depending on the redshift of the absorber}. \nm{\rr{The COS spectra are the co-adds produced by the Hubble Advanced Spectral Products program (HASP; \citealt{Debes24HASP}), and the} detailed procedure for the reduction and co-adding of the (more recent) STIS spectra can be found in \rev{\citet{Kumar26a}}.}

\subsection{Galaxy survey}
\label{sec:galsurvey}

The UV spectroscopy for these programs was followed up with a deep and wide ``wedding cake" spectroscopic redshift survey to identify galaxies near to these quasar lines-of-sight. Each field was observed using the Multi-Unit Spectroscopic Explorer (MUSE; \citealt{Bacon12MUSE}) integral field spectrograph (IFS) in \rev{the adaptive-optics} wide-field mode\nm{, which provides the deepest and highest completeness component of the survey} in a $1' \times 1'$ square around the quasar.

The CUBS Survey observed the field around J2135\rev{$-$}5316 in MUSE for 6840 seconds, up to a $5\sigma$ limiting \nm{magnitude} of 26.9 in pseudo-$r$ band integrated from $6000\AA$ to $7000\AA$,
\nm{with a seeing FWHM of $0.6''$}. In its wide-field mode, MUSE observes a 1 arcmin $\times$ 1 arcmin square with \nm{a spatial sampling} of 0.2 $\rm{arcsec}$ \nm{per spaxel}. The spectral resolution of MUSE is $\delta v \approx 120 \, \rm{km} \, \rm{s}^{-1}$ at $7000 \rm \AA$, with a spectral range of $4800 \, \rm \AA - \nm{9200} \, \rm \AA$. \nm{\citep[For further details on the MUSE observations, see][]{CUBSI}.}

This deep MUSE data was followed up with wider field multi-slit spectroscopy with Magellan, first with Low Dispersion Survey Spectrograph 3 (LDSS3) on the Magellan Clay telescope using the VPH-ALL disperser\nm{, and then, over the widest area, with the} Inamori-Magellan Areal Camera \citep[IMACS;][]{Dressler06IMACS} using the 200l and 150l dispersers. \nm{The magnitude limits and angular coverage  values achieved in the J2135\rev{$-$}5316 field are given in Section \ref{sec:followup}.}

\begin{figure*}[t]
\centering
\includegraphics[width=\textwidth]{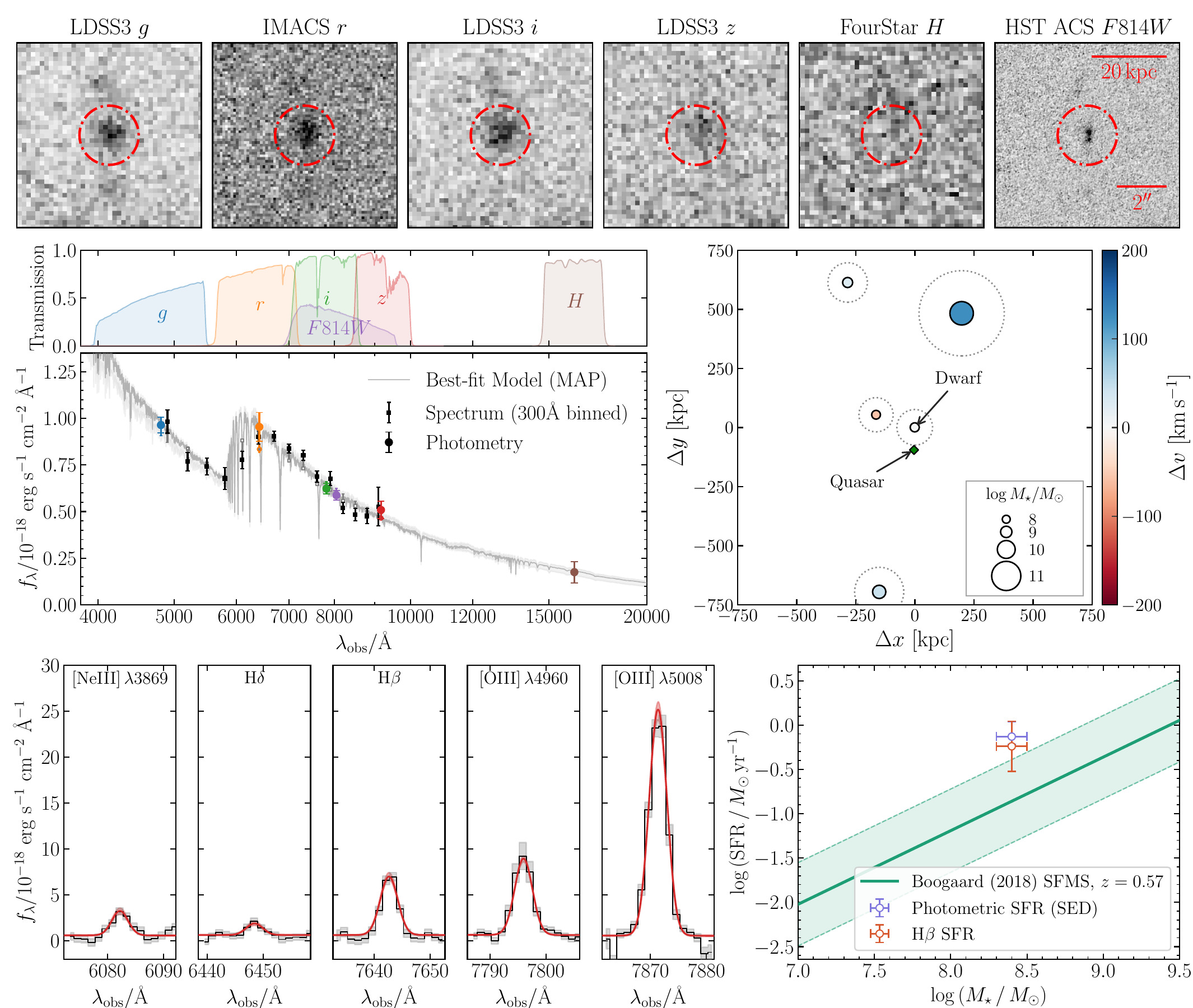}
\caption{\textit{Top row:} 50 kpc $\times$ 50 kpc \nm{($\approx 7.7''\times7.7''$ at $z=0.5717$)} cutout around the dwarf galaxy in IMACS $r$-band; LDSS $g$,$i$,$z$-band; FourStar $H$-band; and higher-resolution HST ACS $F814W$ on the far right. The dwarf galaxy is circled in red.
\textit{\nm{Middle left:}} \nm{The photometric and spectral data for this galaxy are plotted alongside the SED fit. The $300\AA$ binned MUSE spectrum is shown in small black squares, and the photometric points in colored circles centered on each filter's $\lambda_{\rm eff}$, with colors matched to their corresponding transmission curves. \rev{The MUSE spectrum covers $4800$--$9300\,\rm\AA$; the point at $1.6\,\mu$m is the FourStar $H$-band photometry.} The \textsc{bagpipes} SED fit for the system is drawn in dark grey, with grey bands sampling the $68\%$ confidence interval from the posterior. For direct comparison with the data points, the best-fit and posterior are also binned to match the binned MUSE spectrum (white squares with grey outline) and the photometry (grey circles with color matched outline). The transmission curves for the bands are plotted above the spectrum to show the relative contributions of different wavelengths.} The $F814W$-band transmission curve is scaled down arbitrarily for visibility. \textit{Middle right}: \nm{The local environment for this system is shown, with the quasar and dwarf marked.} The neighbors are marked as circles, with the sizes representing their masses, a dotted circle representing the estimated virial radius for the galaxy from \citet{Kravtsov18} and color representing their LOS velocity with respect to the dwarf. This galaxy has a lower-mass dwarf galaxy neighbor at $\rev{168}$ kpc in projected distance, a more luminous $\sim L_\star$ galaxy neighbor at a distance of $\rev{507}$ kpc in projected distance, and two more distant dwarf galaxy neighbors at $>500$ kpc in projected distance. \textit{\nm{Bottom left:}} \nm{All detected emission lines for this system are plotted, from left to right: [\ion{Ne}{3}], H$\delta$, H$\beta$, [\ion{O}{3}].} \rev{The red curve is the joint Gaussian fit with one shared width, $\sigma = 45.6\,\rm km\,s^{-1}$.} \textit{\nm{Bottom right}}: The stellar mass estimate plotted against the photometric SFR and H$\beta$-inferred SFR. The galaxy has an elevated star-formation rate, $\sim\nm{0.5}$ dex ($\sim1$\rev{--}$1.5\sigma$) above the star-forming main sequence from \cite{Boogaard18}.}
\label{fig:galaxy}
\end{figure*}

\nm{The CUBS survey observed all fields in \rev{$r$-band imaging from IMACS, $g$-, $i$-, and $z$-band imaging from LDSS3,} as well as near-infrared imaging in $H$-band from the FourStar infrared camera \citep[][]{Persson13} on Magellan.}
All CUBS fields also have deep, high angular resolution imaging from the Advanced Camera for Surveys \citep[ACS, ][]{Ford98ACS} aboard \textit{Hubble Space Telescope} in the $F814W$-band (Program: DISCS; PI: A Beckett, PID:17815), and \nm{these data are} reduced \nm{using} standard procedures as well as additional methods described in \citet{Prichard22} and \citet{Beckett25}. In the top panel of Figure \ref{fig:galaxy}, we show cutouts of the J2135\nm{\rev{$-$}5316} field images centered on the galaxy, with a physical size scale included.

\subsection{Target selection}
\label{sec:target}

In CUBS Dwarfs \citep[][]{Mishra24}, we selected star-forming dwarf galaxies from this larger sample of foreground galaxies, with stellar masses $\nm{\log M_\star/M_\odot} < 9$ located at projected distances of $<300$ kpc from quasar sightlines, enabling sensitive absorption-line measurements of their circumgalactic medium. We then further narrowed the sample to only include `field' or isolated dwarf galaxies which have no neighbors with $\log M_\star / M_\odot > 9$ at projected distances $< 500$ kpc, and $<500\,\rm km\,s^{-1}$ in velocity. In CUBS Dwarfs, we published absorption-line properties for 91 isolated field dwarf galaxies.

\nm{From that sample, we select here one of the strongest \ion{O}{6} absorbers \rev{($\log N_{\rm OVI}/{\rm cm^{-2}} = 14.25$)} detected in the outer CGM of a dwarf galaxy at $z=0.57$ in the field around quasar J2135\rev{$-$}5316. In particular, this galaxy also has observable unsaturated \ion{H}{1} Lyman-series absorption and multiple metal line detections tracing a wide range of ionization states, enabling robust modeling of the physical and chemical properties of the gas.}

\subsection{Survey completeness}
\label{sec:followup}

\rev{The tiered survey described in Section \ref{sec:galsurvey} gives the following completeness around J2135$-$5316.} In the MUSE FOV ($1 \times 1$ arcminutes) the survey around J2135\rev{$-$}5316 is $100\%$ complete at \nm{$m_{F814W} < 24$}. With LDSS3 and IMACS wide-field components combined, the J2135\rev{$-$}5316 field is $80\%$ complete at $m_r < 23$, and $100\%$ complete at $m_r < 21.5$, out to 3 arcminutes. For a conservative dwarf galaxy mass-to-light ratio ($\Upsilon^*_r \approx 0.8 M_\odot / L_\odot$) \citep[e.g.,][]{IntoPortinari13}, this corresponds to 100\% completeness down to $\log M_\star/M_\odot  \gtrsim  9.1$ within the $384 \rm \, kpc \times 384 \rm \, kpc$ MUSE FOV at $z=0.57$. For the wider field component, the survey is $100\%$ complete down to $\log M_\star/M_\odot \rev{\gtrsim 10.4}$ out to $\sim 1.2 \rm Mpc$ at $z=0.57$. 

We can also quantify completeness using the detectability of emission lines in the J2135\rev{$-$}5316 MUSE data cube. We define a lower-limit for detection as a 5$\sigma$ detection in H$\beta$ emission in \nm{five adjacent spaxels}, resulting in a detection limit of $1 \times 10^{-18} \rm \, erg \, s^{-1} \,cm^{-2}$, corresponding to $\log (L_{{\rm H}\beta} / \nm{\,\rm erg \,\,s^{-1}}) = 39.2$ at $z=0.57$. Using \nm{the star-formation rate calibration of} \citet{Kennicutt12}, this H$\beta$ luminosity corresponds to \nm{a} star-formation rate of \nm{$0.023 \, M_\odot \, \rm yr^{-1}$} \nm{assuming minimal dust extinction}. The corresponding stellar mass limit associated with \nm{that} rate using \nm{the} star-forming main sequence \nm{of \citet{Boogaard18}} is \nm{$\log (M_\star/M_\odot) \approx 7.5$}. \rev{A narrow-band search of the cube at H$\beta$ and [\ion{O}{3}] within $\pm500\,\rm km\,s^{-1}$ of the dwarf's redshift finds no additional line emitters.}

\section{Methods}
\label{sec:methodsec}

\subsection{Photometry and spectral extraction}
\label{sec:photometry}

\rev{We use the \textit{HST} photometry to estimate the total flux and the ground-based Magellan photometry to estimate the galaxy colors.} We run SExtractor \citep{Bertin96SExtractor} on the $r$-band IMACS image to select our system and deblend potential contaminants in the foreground and background. After selecting the image segment centered on our dwarf galaxy, we apply this segmentation map to all the images identically by selecting any pixels that are centered inside the $r$-band segment. \rev{The segment covers $4.9\,{\rm arcsec^2}$, an equivalent circular radius of $1.25''$.} For each image, we then perform local background subtraction by selecting pixels within a $20''$ by $20''$ square centered on the galaxy that has not been assigned a segment by SExtractor. The variance in the local background is then used to compute the error on the flux/magnitude in each band as $\sigma_{\rm flux} = \sigma_{\rm bkg} \times \sqrt{n_{\rm gal \, pixels}}$. \rev{The dwarf is detected at $11$ to $23\sigma$ in the optical bands and at $3.1\sigma$ in $H$, where the FourStar image reaches $5\sigma \approx 23.3$ AB in this aperture.}

\rev{To} compute the magnitude in each band, we first use the zeropoint \nm{provided by the ACS Zeropoint Calculator \citep[][]{Lucas2026ACS}} and measured the dwarf galaxy flux to compute its magnitude in the $F814W$-band. We then assume the $i$-band magnitude is identical to $F814W$-band magnitude. We test this assumption by measuring  the predicted difference between the $i$-band and $F814W$-band \nm{magnitudes for the starburst1, starburst2, and irregular templates from \citealt{Coleman80}, and find the difference to be $\approx0.03$ mag}. This is far lower than the systematic uncertainties in these measurements. We then compute the colors $g - i$, $r - i$, $z - i$, and $H-i$ (after fixing the $F814W$ magnitude to be identical to the $i$-band magnitude, as described earlier). \rev{This combines the absolute flux calibration of ACS with the multi-band coverage of the Magellan imaging.} We also correct the colors and $F814W$-band magnitude for Galactic extinction \citep{SchlaflyFinkbeiner11Reddening}. \nm{We also subtract emission line fluxes from the broadband fluxes using the equivalent widths measured in the MUSE spectrum\rev{, so that the photometry can be compared with stellar population synthesis models that do not include line emission}}.

To extract a 1D spectrum, we utilize the photometric segmentation map to select spaxels that are located within the segment centered on the dwarf galaxy. To remove background light and propagate uncertainties from background fluctuations, we subtract the mean spectrum within a $20''$ by $20''$ square centered on the galaxy that has not been assigned a segment by SExtractor, and propagate the variance of each spaxel to the 1D spectrum as $\sigma^2 = \sigma_{\rm gal}^2 + \sigma^2_{\rm bkg}$, where $\sigma_{\rm gal}$ is the error on the 1D spectrum as inferred from the MUSE error array, and $\sigma^2_{\rm bkg}$ is the empirical measured variance in the background. 

\subsection{Stellar population synthesis and emission-line fitting}
\label{sec:sed}

To characterize the stellar population of the galaxy, we perform spectral energy distribution (SED) fitting using \texttt{bagpipes} \citep{Carnall18BAGPIPES}. We simultaneously model the $g$, $r$, $i$, $z$, $H$, and $F814W$-band photometry along with the 1-D MUSE spectrum. We also mask emission lines \nm{and} night sky contamination, and allow \nm{a} \rev{third-order} Chebyshev polynomial fit to correct the spectrophotometry of the MUSE spectrum to the observed photometry. We adopt an exponential parametrization of the star-formation history and \cite{Calzetti00Dust} dust extinction curve. \rev{The models use the BC03 stellar library with a Kroupa IMF and no nebular emission; the spectrum is fit at its native sampling with the redshift fixed at $z=0.5717$, and the free parameters are the age, $e$-folding time, and formed mass of the exponential star-formation history, the stellar metallicity, $A_V$, the four Chebyshev coefficients, and a noise-scaling term.} The \nm{middle-left} panel of Figure \ref{fig:galaxy} shows the SED fit alongside the MUSE \rev{spectrum and photometry}, binning at $\nm{300} \AA$ intervals for visualization purposes. We use the $F814W$-band magnitude to set an overall normalization and peg the $i$-band LDSS3 to that value\nm{, as verified in Section \ref{sec:photometry}}, then rescale the other bands $g$, $r$, $z$, $H$ to preserve the relative colors $g - i$, $r - i$, $z - i$, $H - i$, respectively.

To compute emission line fluxes, we fit the detected emission lines ([\ion{Ne}{3}], H$\beta$, H$\delta$, [\ion{O}{3}]) with \rev{single} Gaussian profile\rev{s that share one free width,} using a custom fitting code built with \nm{the} Astropy \texttt{modeling} and \texttt{fitting} packages, and accounting for the MUSE LSF as measured in \citealt{Bacon17}. To compute uncertainties, we use a Markov Chain Monte Carlo (MCMC) approach with \texttt{emcee} \citep[][]{ForemanMackey13}. \rev{The fitted intrinsic width, after forward-modeling the MUSE line-spread function, is $\sigma = 45.6^{+2.2}_{-2.1}\,\rm km\,s^{-1}$. [\ion{O}{2}] $\lambda\lambda3727, 3729$ falls at $5858\,\rm\AA$, inside the wavelength range blocked by the MUSE adaptive-optics laser notch filter, and is not covered.}

\subsection{Voigt profile fitting}
\label{sec:voigt}

We measure column densities by fitting Voigt profiles to each detected ion \rev{in the continuum-normalized spectrum}. We developed our own Voigt profile fitting code (similar to our emission line fitting code and first used in \citealt{Mishra24}) built from Astropy's \texttt{modeling} and \texttt{fitting} packages, to find the least-squares minimized best-fit model. We then use \texttt{emcee} \citep{ForemanMackey13} to explore the full posterior distribution of the fitting \nm{parameters}.

The \ion{H}{1} absorption \nm{associated with the dwarf galaxy} is clearly asymmetric and requires two components, while all metal ions and the stronger \ion{H}{1} component share similar central velocities and broadening parameters. We therefore treat these as a single ``Main (low ionization)'' component in Table \ref{tab:voigt}, tying their central velocity $v$ to a common value. This follows the approach of previous studies of similar systems, which tie $v$ between the main \ion{H}{1} and any associated cool absorbers and decompose the broadening by element into thermal and non-thermal contributions \nm{\citep[e.g.,][]{Rauch96,Rudie19KBSS, Zahedy21CUBSIII, Qu22CUBSV, Kumar24}},
\begin{equation}
    b_{\rm tot}^2 = b_{\rm therm}^2 + b_{\rm NT}^2 = \frac{2 k_B T}{m_{\rm ion}} + b_{\rm NT}^2.
\end{equation}
\nm{For gas at a common $T$ and $b_{\rm NT}$, $b_{\rm tot}$ must decrease with increasing ion mass. The measured widths of \ion{H}{1}, \ion{C}{3}, and \ion{Si}{4} follow that ordering and are consistent with a single cool phase, so we fit them with a shared $T$ and $b_{\rm NT}$. The \ion{C}{4} and \ion{O}{6} lines are slightly broader than a cool phase at this temperature allows for their masses, so they are instead fit with independent $b_{\rm tot}$ (and no constraint on $T$ or $b_{\rm NT}$); the ionization modeling in Section \ref{sec:onephase} independently confirms that they cannot arise in the same gas as the low ions.}

\nm{\ion{C}{2}, \ion{Si}{2}, \ion{N}{2}, and \ion{N}{3} are not detected at sufficient significance to be treated as detections.} Therefore, to compute the upper limits for absorption associated with the other detected metal-bearing systems, we fit Voigt profiles to each of these ions with \rev{$b_{\rm tot}$ and $v$ restricted to} the $95\%$ credible interval\rev{s} of the \ion{C}{3} absorption \rev{rather than fixed}. Therefore, these upper limits represent the $2\sigma$ upper limit on the column density of an absorber associated with the \ion{C}{3}, which we assume to be dominated by the \rev{low-ionization phase}. \rev{\ion{Si}{4} is detected at $\approx2\sigma$. We retain it as a measurement, and show in Section \ref{sec:coolphase} that treating it as an upper limit instead turns the $\alpha$ abundances into bounds and leaves the physical conditions unchanged.} \rev{Ions whose transitions fall below the Lyman limit of the $z=0.6226$ absorber are not constrained (Section \ref{sec:absorption}).}

For each line, we simultaneously fit local continuum fluctuations using a cubic spline with multiple nodes, where the $(\rm flux, \lambda)$ position of each node is a free parameter. We allow for a free node every $\sim200 \rm \, km\,s^{-1}$ of spectrum in a $ \pm600\,\rm km\,s^{-1}$ window around the systemic redshift of the galaxy. (The exact number of nodes varies depending on the contamination in the spectrum within that window.) By marginalizing over the uncertainties in continuum node position when reporting our column densities, we account for \nm{the} error associated with potential continuum \nm{uncertainty} during the first stage.

\subsection{Photoionization modeling}
\label{sec:pie}

To interpret the \rev{absorption of the low-ionization phase} in PIE, we run a grid of single phase, plane parallel photoionization models computed with \textsc{Cloudy} v22.02 \nm{\citep{Ferland17, Chatzikos23}}. Each cloud is a single density slab illuminated by the \nm{FG20} metagalactic UV background \nm{\citep{FaucherGiguere20}} evaluated at the galaxy redshift $z=0.5717$ at a temperature floor of $\log T / \rm K = 3.7$. The gas has a single, uniform hydrogen density $n_{\rm H}$, \nm{and} the grids are run at \nm{solar relative abundances} \citep{Asplund09}. The photoionization temperature, $T_{\rm PIE}$, is otherwise solved self-consistently from the balance of photoionization heating and radiative cooling (photoionization equilibrium, PIE). Each model is stopped at a fixed total hydrogen column $N_{\rm H}$, with the ``double optical depths" and ``iterate to convergence"  \textsc{Cloudy} options enabled. In a later step, we can scale each of the individual elements (or groups of elements, e.g., $\alpha$-elements) away from the solar expectation to compute relative abundances. \nm{The grid spans three axes: the metallicity $\log Z/Z_\odot=[{\rm O/H}]$ from $-2.3$ to $+1.05$, the density $\log n_{\rm H}/{\rm cm^{-3}}$ from $-5.125$ to $-2.5$, and the stopping column $\log N_{\rm H}/{\rm cm^{-2}}$ from $17$ to $23$, each sampled finely enough ($0.075$--$0.125$ dex) that interpolation error is negligible compared with the measurement uncertainties.} While the metallicity is set via oxygen, we include \nm{separate} scaling factors for C and N, so that we can set direct constraints on $\rm[C/H]$ and $\rm[N/H]$. \nm{We do not rerun the \textsc{Cloudy} grid for different relative abundance patterns as the \nm{ion ratios of the same element (e.g., \ion{C}{2} / \ion{C}{3})} depend weakly on the exact abundance pattern \citep[for details, see][]{Kumar25}}. Silicon, however, has similar nucleosynthetic origins to oxygen, being an $\alpha$ element. Therefore, we assume minimal scatter in their ratio, $\rm [Si/O] = 0 \pm 0.1$ \rev{\citep[e.g.,][]{Nomoto06, Kobayashi20}}. We then interpolate this grid, so that our model can predict the column densities of \ion{H}{1} and of the metal ions of interest (\ion{C}{2}, \ion{C}{3}, \ion{C}{4}, \ion{N}{2}, \ion{N}{3}, \ion{Si}{2}, \ion{Si}{4}, \ion{O}{4} and \ion{O}{6}\nm{)}, as a function of density $n_{\rm H}$, total column density $N_{\rm H}$, metallicity \nm{$\rm [O/H]$}, and relative abundances.

\nm{To explore the more highly ionized gas, we also run a second \textsc{Cloudy} grid, this time \rev{imposing} the temperature \rev{rather than solving for it}, with additional photoheating beyond the extragalactic UV background.} Physically, this corresponds to allowing for additional energy \rr{(e.g., gravitational energy dissipated in shocks, or winds and outflows)}, while still \nm{maintaining} ionization equilibrium at a set temperature \nm{and density}. This new grid spans the density $\log n_{\rm H}/{\rm cm^{-3}}$ from $-5.5$ to $-2.5$ in steps of $0.1$ dex, and the temperature $\log T / \rm K$ from $4.0$ to $6.0$ in steps of $0.1$ dex. Our use for this grid only involves looking at ion fractions, \nm{which are} independent of total column $\log N_{\rm H}\nm{/{\rm cm^{-2}}}$ and metallicity $Z/Z_\odot$, which we fix to be near the best-fit values \rev{of the low-ionization phase} for total column density and metallicity ($\log N_{\rm H} /\rm cm^{-2} = 19$ and $\log Z/Z_\odot = -1$, respectively, as shown in Section \ref{sec:coolphase})\rev{, so the choice does not affect the results}.

\section{Results}
\label{sec:results}

\subsection{Dwarf galaxy properties}
\label{sec:galprop}

\rev{The spectroscopic properties of the dwarf are summarized in the bottom panels of Figure \ref{fig:galaxy} and in Table \ref{tab:emission_lines}.} The stellar mass of the dwarf galaxy \nm{inferred from \rev{the stellar population synthesis fit described in Section \ref{sec:sed}}} is $\log M_\star/M_\odot= 8.4\pm0.1$ with a mass-weighted stellar age of $\log t_{\rm age} / {\rm Gyr} = -0.28^{+0.14}_{-0.22}$, a 100 Myr averaged SFR of $\log {\rm SFR / M_\odot yr^{-1}} = -0.13^{+0.17}_{-0.09}$, and an $A_{\rm V} = 0.16^{+0.22}_{-0.11}$ from dust using the \cite{Calzetti00Dust} extinction law. In the lower right \nm{panel of} Figure \ref{fig:galaxy}, we \rev{compare the galaxy's properties with} the star-forming main sequence from \cite{Boogaard18}. This dwarf galaxy lies 0.5 dex above the mean relation, and in good agreement with the H$\beta$ inferred star-formation rate. Using the mass-metallicity relation, the expected gas-phase metallicity of this system is $[\alpha/\rm H] = -0.7 \pm 0.2$ \citep{Berg12}\rev{, where the uncertainty is dominated by the $0.15$ dex intrinsic scatter of the relation}.

The best-fit \rev{emission-line model is compared with the MUSE spectrum of the dwarf} in the \nm{bottom-left} panel of Figure \ref{fig:galaxy}\rev{, drawn} as a red line, with the 68\% confidence interval band around the best-fit curve. \nm{Table \ref{tab:emission_lines} lists the measured flux of each line with its uncertainty}, as well as \nm{the} inferred emission line \nm{luminosity, computed as} $L_{\rm line} = 4 \pi D_L^2 F$, where $D_L$ is the luminosity distance at $z=\nm{0.5717}$.

\begin{deluxetable}{lcc}
\tablecolumns{3}
\tablecaption{Emission line fluxes and luminosities.}
\label{tab:emission_lines}
\tablehead{
    \colhead{Line} &
    \colhead{$\log\,(F\,/\,\mathrm{erg\,s^{-1}\,cm^{-2}})$} &
    \colhead{$\log\,(L\,/\,\mathrm{erg\,s^{-1}})$}
}
\startdata
{[Ne\,\textsc{iii}]}\,$\lambda3869$ & $-16.93^{+0.05}_{-0.06}$ & $40.22^{+0.05}_{-0.06}$ \\
\nm{H$\delta$}                      & \nm{$-17.26^{+0.08}_{-0.10}$} & \nm{$39.89^{+0.08}_{-0.10}$} \\
\nm{H$\beta$}                       & \nm{$-16.57^{+0.03}_{-0.03}$} & \nm{$40.58^{+0.03}_{-0.03}$} \\
{[O\,\textsc{iii}]}\,$\lambda4960$  & $-16.46^{+0.02}_{-0.02}$ & $40.69^{+0.02}_{-0.02}$ \\
{[O\,\textsc{iii}]}\,$\lambda5008$  & $-15.99^{+0.02}_{-0.02}$ & $41.16^{+0.02}_{-0.02}$ \\
\enddata
\tablecomments{\nm{Lines are listed in order of increasing rest-frame wavelength. The uncertainties given are statistical and do not include systematics from flux calibration.}}
\end{deluxetable}

Nominally, we can use the H$\beta$/H$\delta$ \nm{ratio} to estimate reddening around the star-forming regions of this galaxy. However, the S/N of H$\delta$ prevents a reliable dust \nm{estimate} using the Balmer emission line ratios. Therefore, we can use the star-formation rate main sequence relation for H$\beta$ derived from MUSE-Deep in \cite{Boogaard18} to estimate the star-formation rate (SFR) using \cite{Kennicutt12}. \nm{Because we have no Balmer-decrement constraint on $A_{\rm V}$, we make no dust correction to the H$\beta$ flux, and this star-formation rate therefore serves as a lower limit.}
We find that both the H$\beta$ and continuum inferred SFR are consistent with an elevated star-formation rate, approximately $1$\rev{--}$1.5\sigma$ above the median relation, as shown in the lower right panel of Figure \ref{fig:galaxy}. 

The dwarf galaxy is the nearest galaxy to the quasar sightline at an angular distance of $\sim \rev{15''}$ or 93 kpc \nm{in projected distance}. \nm{The next closest galaxy is fainter still, at $0.008\,L_\star$ \nm{($\log M_\star/M_\odot = 8.3$)} compared to $0.07\,L_\star$ \nm{($\log M_\star/M_\odot = 8.4$)} for the dwarf itself, and lies at $\sim \rev{26''}$ in angular separation or \rev{168} kpc in projected distance}\rev{\footnote{$L_\star$ refers to the characteristic rest-frame $r$-band absolute magnitude of $M_r=-21.5$ from \citet{Loveday12}.}}. The nearest massive ($\sim L_\star$) galaxy\nm{, with $\log M_\star/M_\odot = 10.6$,} is at \rev{507} kpc \nm{in projected distance}. Within a 1 Mpc radius, the system contains two more dwarf galaxies ($0.1 L_\star$ and $0.15 L_\star$\nm{, with $\log M_\star/M_\odot = \rev{8.8}$ and $\rev{9.0}$ respectively}). \rev{In units of their own virial radii the neighbors lie at $d_{\rm proj}/R_{\rm vir} = 2.9$ and $3.3$ from the sightline, and the two dwarfs within 1 Mpc at more than $5R_{\rm vir}$.} At the largest scales probed by CUBS, the dwarf galaxy is within 4 Mpc \nm{in projected distance} of two galaxy groups. \nm{All distances and velocity offsets quoted here are measured at the redshift of the dwarf, $z=0.5717$.} \nm{Stellar masses are from Bagpipes SED fits to the Magellan photometry (Johnson et al. (in prep)), except for the dwarf itself, for which we adopt the dedicated fit \rev{described} in Section~\ref{sec:sed}, which includes the MUSE spectrum and HST photometry as well.}

\subsection{Absorbing circumgalactic medium}
\label{sec:absorption}

At the systemic redshift of the galaxy $z=0.5717$, we search for absorption within $500 \rm \,km\,s^{-1}$\nm{, a window chosen to comfortably exceed the escape velocity of a halo of this mass \rev{($v_{\rm esc} \approx 104^{+12}_{-12}\,\rm km\,s^{-1}$ at 93 kpc)} so that any bound gas, and any recently launched outflow, falls inside it}.
We find strong detections in \ion{H}{1} at Ly$\beta$ $\lambda \rm 1025\AA$, \nm{Ly$\gamma$ $\lambda \rm 972.5\AA$, and Ly$\delta$ $\lambda \rm 949.7\AA$}. For metal ions, we find strong absorption in \ion{C}{3} $\lambda$977, \ion{C}{4} $\lambda\lambda 1548, 1550{\rm \AA}$, \ion{O}{4} $\nm{\lambda}$787, \ion{O}{6} $\lambda\lambda 1031, 1037{\rm \AA}$\nm{, and a weaker detection of \ion{Si}{4} $\lambda\lambda 1393, 1402{\rm \AA}$}. At this redshift, the spectral range of COS ($1140-1840 \rm \AA$) also covers many other commonly detected ions. However, due to a Lyman limit system (LLS) at $z=0.6226$, and a second partial Lyman limit system (pLLS) at $z=0.446$, we measure very little quasar flux blueward \nm{of} the Lyman limit at $z=0.6226$ (1480$\rm \AA$). \nm{The one exception is \ion{O}{4} $\lambda$787, discussed below.}

Table \ref{tab:voigt} lists the best-fit column densities $\log N/{\rm cm^{-2}}$ and the shared \rev{central velocity} $v$ for all metal-bearing absorbers, along with the joint $T$ and $b_{\rm NT}$ constraints (and the implied $b_{\rm tot}$) for the \rev{ions of the low-ionization phase}. For the \rev{high-ionization} ions we report only $b_{\rm tot}$. \nm{The shared \rev{temperature of the low-ionization phase} is $\log T / {\rm K} = \rev{4.16^{+0.14}_{-0.11}}$, with a non-thermal width $b_{\rm NT} = \rev{21.3^{+1.3}_{-1.8}}\,\rm km\,s^{-1}$.}

\begin{figure*}[t]
\centering
\includegraphics[width=0.95\textwidth]{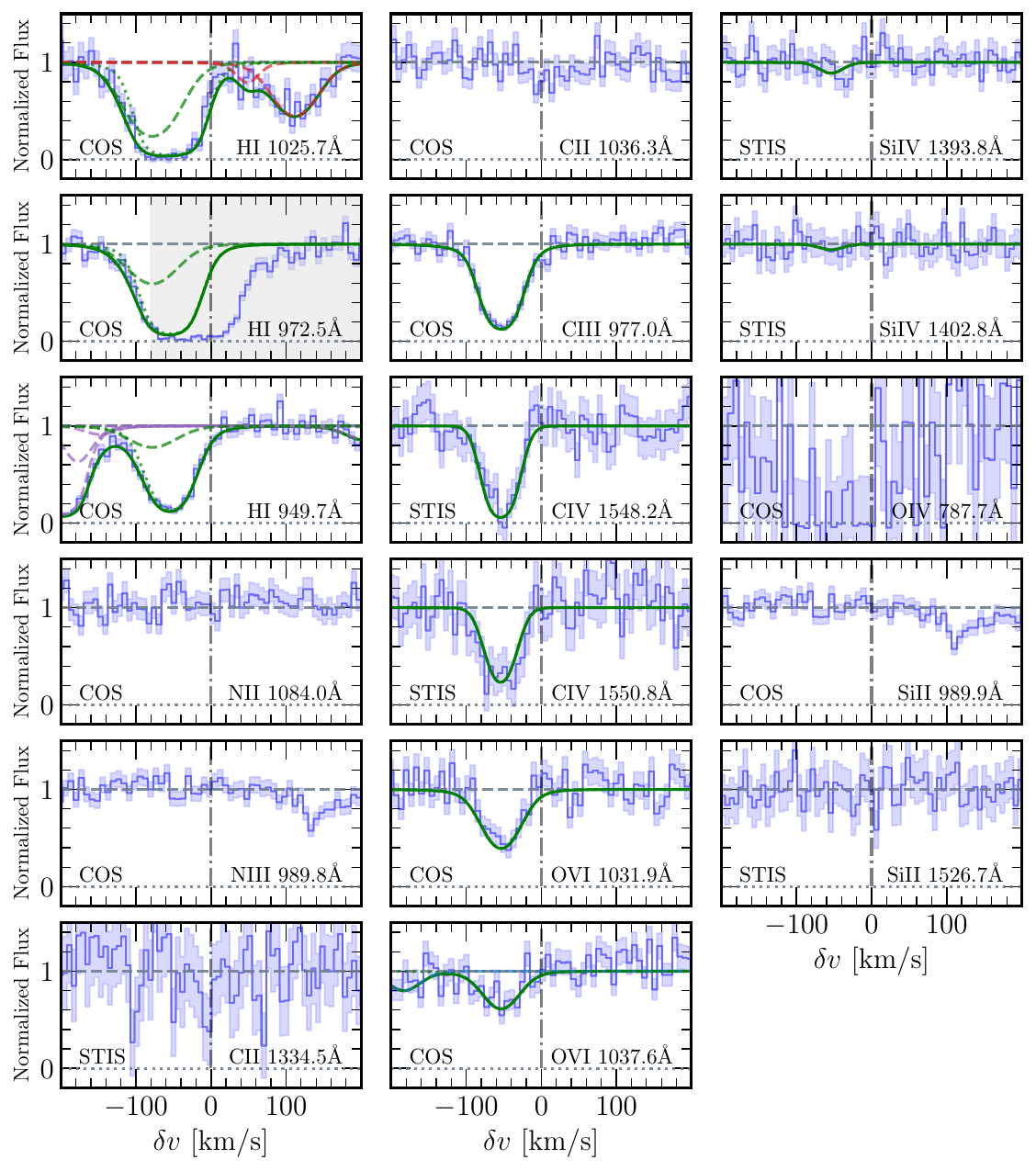}
\caption{The absorption associated with the CGM of the dwarf galaxy for various ions, plotted against $\delta v$, or the relative velocity of the absorption with respect to the galaxy systemic redshift $z=0.5717$. In each panel, the blue solid line plots the normalized flux, with the blue band indicating the error at each pixel value. For each ion we plot the best-fit Voigt profile + varying continuum model in green. In dotted green lines, we also plot the individual Voigt profile components alongside the varying continuum fit in dotted orange lines. For both sets of dotted lines, \nm{we plot the} $68\%$ credible interval, showing the uncertainty for each component of the model. We bin both the COS and STIS spectra by 3 pixels for visualization purposes. The Ly$\gamma$ absorption is contaminated, so only the blue side of the absorption is fitted, while the remaining velocity range is masked (grey). \rev{The purple dashed curves in the Ly$\delta$ panel are the Lyman series of the $z=0.6226$ Lyman-limit system, fit jointly; the red dashed curve in the Ly$\beta$ panel is Ly$\alpha$ of a foreground absorber at $z=0.3261$.} \nm{\ion{C}{2}, \ion{Si}{2}, \ion{N}{2}, and \ion{N}{3}} are plotted here showing the best-fit Voigt profile alongside the $68\%$ credible intervals, however, these ions do not have significant enough absorption and are therefore reported as upper limits in Table \ref{tab:voigt}.}
\label{fig:absorption}
\end{figure*}

The \ion{H}{1} Ly$\gamma$ absorption is contaminated redward of $\sim 80\,\rm km\,s^{-1}$ \rev{by Ly$\alpha$ of a system at $z=0.2574$}, so we mask this portion of the spectrum during fitting, as shown by the grey region in Figure \ref{fig:absorption}. The \ion{H}{1} Ly$\delta$ is also slightly contaminated by the Lyman limit system at $z=0.6226$ \citep[][]{CUBSI, Zahedy21CUBSIII}. \nm{To account for this contamination,} \rev{we} take the best-fit values from \citet{Zahedy21CUBSIII} and their uncertainties as priors, and simultaneously fit the LLS absorbers alongside the absorption associated with the dwarf galaxy.

The LLS at $z=0.6226$ \rev{strongly suppresses the quasar flux} blueward \nm{of} $\lambda\approx 1480\AA$, blocking constraints on potential absorption in \nm{\ion{O}{2} $\lambda834$, \ion{O}{3} $\lambda\rev{832}$, \ion{N}{4} $\lambda765$, \ion{S}{3} $\lambda724$, \ion{S}{4} $\lambda810$, \ion{S}{5} $\lambda786$, and \ion{S}{6} $\lambda933$}. However, the spectrum in the far blue-end of the COS wavelength range begins to recover (due to the $\nu^{-3}$ dependence of the neutral hydrogen cross section), enabling a weak constraint on \ion{O}{4} column density from \nm{the} $\lambda 787$ \nm{transition}. \nm{Blueward of this point, however,} the throughput of the G130M grating becomes too low, leading to lower SNR.

\begin{deluxetable*}{lllllll}
\tablecolumns{7}
\tablecaption{Best-fit parameters from Voigt profile fit}
\label{tab:voigt}
\tablehead{
    \colhead{Component} & \colhead{Ion} & \colhead{$\log N$} & \colhead{$v$} & \colhead{$b_{\rm NT}$} & \colhead{$\log T$} & \colhead{$b_{\rm tot}$} \\
    \colhead{} & \colhead{} & \colhead{$(\rm cm^{-2})$} & \colhead{$(\rm km\,s^{-1})$} & \colhead{$(\rm km\,s^{-1})$} & \colhead{$(\rm K)$} & \colhead{$(\rm km\,s^{-1})$}
}
\startdata
\nm{Main (low ionization)} &  &  & $-54.3^{+0.6}_{-0.7}$ & $21.3^{+1.3}_{-1.8}$ & $4.16^{+0.14}_{-0.11}$ &  \\
 & \ion{H}{1}  & $15.73^{+0.04}_{-0.05}$ &  &  &  & $26.5^{+1.2}_{-1.1}$ \\
 & \ion{C}{3}  & $14.04^{+0.09}_{-0.06}$ &  &  &  & $21.7^{+1.3}_{-1.6}$ \\
 & \ion{Si}{4} & $12.43^{+0.18}_{-0.27}$ &  &  &  & $21.5^{+1.3}_{-1.7}$ \\
 & \ion{C}{2}  & $<\nm{13.26}$ &  &  &  &  \\
 & \ion{Si}{2} & $<12.83$ &  &  &  &  \\
 & \ion{N}{2}  & $<13.29$ &  &  &  &  \\
 & \ion{N}{3}  & $<13.19$ &  &  &  &  \\
\nm{Main (high ionization)} &  &  & $-54.3^{+0.6}_{-0.7}$ &  &  &  \\
 & \ion{C}{4}  & $14.20^{+0.07}_{-0.06}$ &  &  &  & $22.9^{+1.7}_{-1.7}$ \\
 & \ion{O}{6}  & $14.25^{+0.04}_{-0.04}$ &  &  &  & $24.6^{+3.0}_{-1.9}$ \\
 & \ion{O}{4}  & $>13.58$ &  &  &  &  \\
\hline
\rr{Nuisance} (no metals) &  &  & $-79.1^{+8.5}_{-11.5}$ &  &  &  \\
 & \ion{H}{1}  & $14.81^{+0.22}_{-0.23}$ &  &  &  & \nm{$37.3^{+4.6}_{-5.0}$} \\
\enddata
\tablecomments{\nm{The Main absorber is a single kinematic component, so the low- and high-ionization rows share the same $v$. Values on a component row apply to every ion listed beneath it\rev{; blank cells are either inherited from the component row or not applicable}. Only the low-ionization phase (\ion{H}{1}, \ion{C}{3}, \ion{Si}{4}, and the metals listed as limits) is described by a shared non-thermal width $b_{\rm NT}$ and temperature $T$; \ion{C}{4} and \ion{O}{6} occupy separate phases and are fit with independent widths.} The total Doppler width $b_{\rm tot}=\sqrt{b_{\rm NT}^2 + 2k_BT/m_{\rm ion}}$ is tabulated for every detected ion, using the shared $(b_{\rm NT},T)$ for the \rev{low-ionization phase} and \nm{each ion's own fitted width} for \ion{O}{6} and \ion{C}{4}. Limits are $2\sigma$; the \ion{O}{4} lower limit is from the apparent optical depth \rr{of the saturated line} (it is not included in the fit). \nm{The absorber lies at a projected distance of 93 kpc from the galaxy, or $1.2\,R_{\rm vir}$ for $R_{\rm vir}=75$ kpc.} \rr{The Nuisance component has no associated metal absorption and is not used in the ionization modeling.}}
\end{deluxetable*}

\subsection{Ionization structure}
\label{sec:ionization}

\subsubsection{Failure of a single-phase model}
\label{sec:onephase}

\begin{figure*}[t]
\centering
\includegraphics[width=\textwidth]{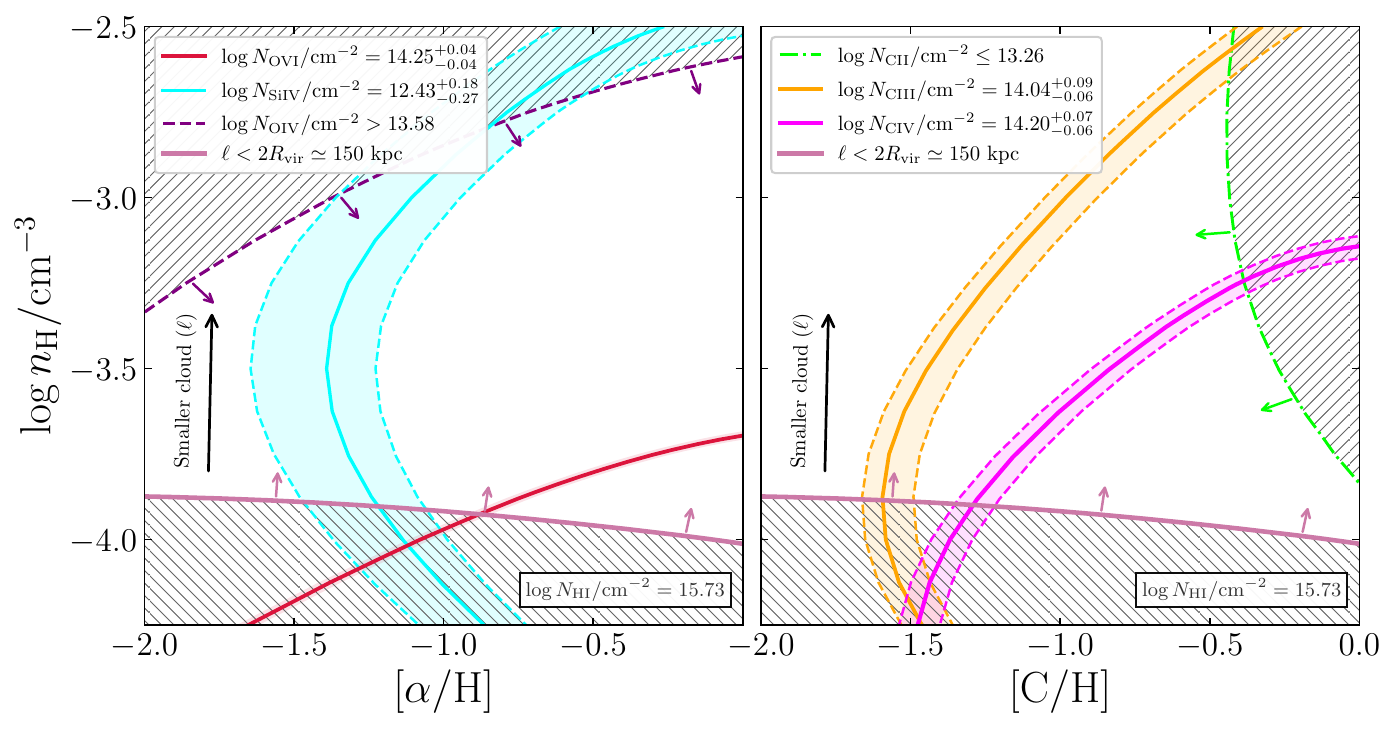}
\caption{\rr{Test of a single-phase photoionization-equilibrium (PIE) model for the absorber. Each column density curve (see legend) traces the densities and abundances at which a single PIE cloud with the \ion{H}{1} column density of the Main component, $\log N_{\rm HI}/{\rm cm^{-2}} = 15.73$, reproduces the measured column density (or limit) of one ion, with bands showing the $1\sigma$ range of the measured columns. The black arrow in each panel points toward smaller cloud sizes, $\ell \equiv N_{\rm H}/n_{\rm H}$, which decrease by 1 dex per arrow length. \emph{Left:} The \ion{O}{6} (red) and \ion{Si}{4} (cyan) curves intersect at $\rm [\alpha/H] \approx -1.2$ and $\log n_{\rm H}/{\rm cm^{-3}} \approx -4.1$, a PIE solution consistent with the \ion{O}{4} lower limit (purple dashed curve, which excludes the hatched region in the upper left). This low density requires an unphysically large cloud size of $\ell \approx 300$ kpc (Section \ref{sec:onephase}). The pink line marks the largest allowed cloud size, $\ell < 2R_{\rm vir} = 150$ kpc, set by the non-detection of \ion{O}{6} at $d_{\rm proj} > 2R_{\rm vir}$ around dwarf galaxies of this mass \citep{Mishra24}, and the hatched region below it is excluded. \emph{Right:} The \ion{C}{3} (orange) and \ion{C}{4} (magenta) bands overlap only below the pink line, and the \ion{C}{2} upper limit (green dash-dotted curve) excludes the hatched region at high density and [C/H]. A single-phase PIE model therefore cannot simultaneously reproduce the \ion{H}{1}, \ion{O}{6}, and \ion{C}{4} absorption, motivating a multiphase solution.}}
\label{fig:onephase}
\end{figure*}

At first glance, the kinematic structure of the absorption profiles for \ion{C}{3}, \ion{C}{4}, and \ion{O}{6} seem well aligned, and could potentially be modeled as a single\rev{-}phase PIE model\rev{, one cloud of uniform density in equilibrium with the UV background, using the \textsc{Cloudy} grid described in Section \ref{sec:pie}}. \rev{In Figure \ref{fig:onephase}, we test whether one such cloud with the measured \ion{H}{1} column density can reproduce the column densities of all the detected ions.}

\nm{Under the assumption of a single-phase PIE solution, all the \ion{O}{6} and \ion{H}{1} absorption must originate from the same gas.} In \rev{the left panel of} Figure \ref{fig:onephase}, we show all the density and metallicity combinations at a fixed \rev{\ion{H}{1}} column density. We then overplot \rev{the regions of parameter space allowed by the measured \ion{O}{6} and \ion{Si}{4} columns and by the \ion{O}{4} lower limit, as colored bands spanning the median and $1\sigma$ column densities}. \rr{Each curve reaches its lowest abundance at the density where the fraction of that ion relative to \ion{H}{1} peaks.} \nm{Silicon and oxygen are both} $\alpha$ elements\nm{, so they are} expected to have similar relative abundances. \rr{An arrow in each panel points toward smaller cloud sizes, $\ell \equiv N_{\rm H}/n_{\rm H}$, which at fixed \ion{H}{1} column density shrink as the density rises.} \nm{We also mark the maximum path length we allow, $\rev{\ell} < 2R_{\rm vir} = 150$ kpc, taken from \citet{Mishra24} as the maximum extent of the CGM for galaxies of this mass\rr{; a cloud of this diameter centered at $R_{\rm vir}$ and intersecting our sightline already extends from the galaxy out to $2R_{\rm vir}$, beyond which CUBS Dwarfs detects no \ion{O}{6}}. \nm{At the measured \ion{H}{1}, the intersection between the measured \ion{Si}{4} and \ion{O}{6} curves falls below this line}, inside the excluded region, so a single phase producing both the \ion{H}{1} and the \ion{O}{6} would have to be larger than the CGM itself. This mirrors conclusions reached for $L_\star$ galaxies \citep[e.g.,][]{Werk16COSHalos, McQuinnWerk18, Qu24CUBSVII}. \rr{At the intersection ($\log n_{\rm H}/{\rm cm^{-3}} \approx -4.1$ and $\ell \approx 300$ kpc), such a phase would also hold more oxygen than the galaxy has produced, $\log M_{\rm O}/{\rm M_\odot} \approx 7.5$ against $6.8$, computed as in Section \ref{sec:nonpie}.}}

Moving to \ion{C}{3} and \ion{C}{4}, it is likely that the former is part of a cool, photoionized phase which makes up the majority of the \ion{H}{1} absorption, but given the kinematic alignment of the two ions, it is unclear \nm{what} fraction of the \ion{C}{4} absorption can also be assigned to this phase. \nm{In the right panel of Figure \ref{fig:onephase} we therefore consider whether the \ion{C}{4} originates in the \rev{low-ionization phase} or in the \ion{O}{6}-bearing phase, by plotting} the $\rm [C/H]$ \rev{versus} $n_{\rm H}$ \nm{plane}. We overplot the detected \ion{C}{3} column density along with a 1$\sigma$ confidence interval in orange, alongside the \ion{C}{2} upper limit from the non-detection. \nm{This sets an upper bound on the density, $\log n_{\rm H} / \rm cm^{-3} \lesssim -2.5$, where the orange band enters the region ruled out by the \ion{C}{2} upper limit (green), while the $\rev{\ell} < 2R_{\rm vir}$ bound sets the complementary lower bound.} We also overplot the detected \ion{C}{4} column density and 1$\sigma$ band\nm{, which only intersect the \ion{C}{3} permitted region at path lengths beyond $2R_{\rm vir}$}. This means that the \ion{C}{4} absorption cannot fully be explained by a single photoionized phase alongside the \ion{H}{1} and \nm{\ion{C}{3}}. With \ion{C}{4} and \ion{O}{6} \nm{shown not to arise in the same phase as the \ion{H}{1}}, we model the remaining ions (detections in \ion{H}{1}, \ion{C}{3}, and \ion{Si}{4}) as a single PIE phase using \rev{the \textsc{Cloudy} grid of Section \ref{sec:pie}} in the next section.

\subsubsection{\rev{The low-ionization phase}}
\label{sec:coolphase}

\begin{figure*}[]
\centering
\includegraphics[width=\textwidth]{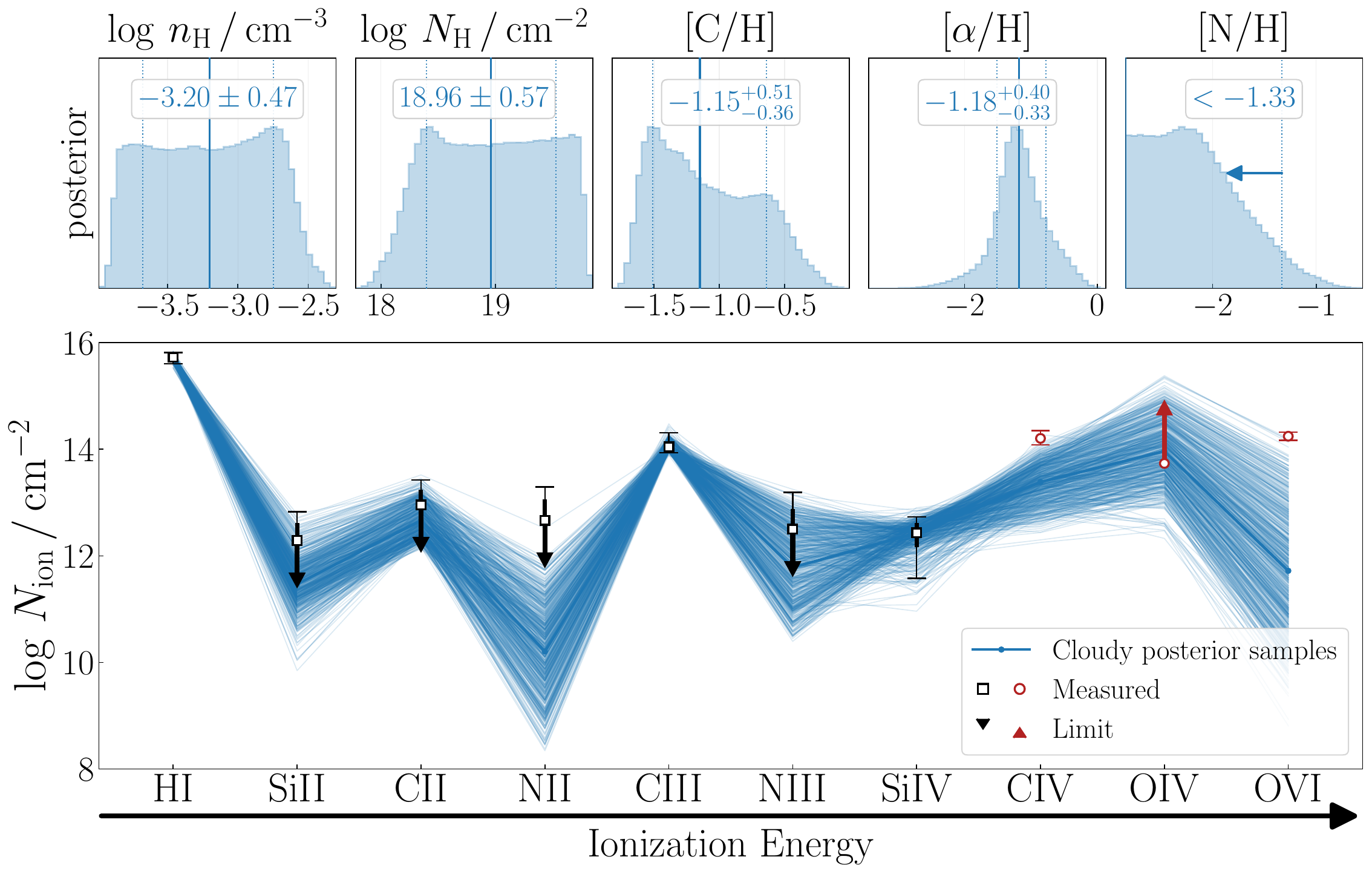}
\caption{Posterior summary of the single-phase \rev{\textsc{Cloudy}} photoionization models \nm{using the FG20 UV background \citep[][]{FaucherGiguere20}}. \textit{Top}: 1-D marginalized posteriors of the hydrogen density $\log n_{\rm H}\nm{/{\rm cm^{-3}}}$, total hydrogen column $\log N_{\rm H}\nm{/{\rm cm^{-2}}}$, and the abundances [C/H], [$\alpha$/H], and [N/H]; vertical lines mark the median and 16th/84th percentiles, and the boxed value gives the median $\pm1\sigma$ (a $2\sigma$ upper limit, ``$<$'', for [N/H]). \textit{Bottom}: \rev{\textsc{Cloudy}}-predicted ion column densities versus ion, ordered left-to-right by increasing ionization energy (H I fixed at left). Faint blue lines are individual posterior draws and the solid blue line is their median. Voigt-profile column densities measured from the data are overlaid: black squares with $1\sigma$/$2\sigma$ error bars are detections used to constrain the fit; black squares with one-sided error bars and a downward arrow are ions included as one-sided upper limits in the likelihood; red symbols denote \nm{higher ion} measurements excluded from the fit (circles, detections; arrow, the \ion{O}{4} limit) and are assumed to originate from a higher ionization state phase. The likelihood is a Gaussian-mixture model of the joint Voigt-profile posterior evaluated in log column density space.}
\label{fig:cloudy}
\end{figure*}

\rev{The measured column densities of \ion{H}{1}, \ion{C}{3}, and \ion{Si}{4} are fit to the PIE grid described in Section \ref{sec:pie}, with the density $\log n_{\rm H}/{\rm cm^{-3}}$, the total column $\log N_{\rm H}/{\rm cm^{-2}}$, the metallicity $\rm [O/H]$, and the carbon and nitrogen scaling factors as free parameters, and the \ion{Si}{4} column entering through $\rm [Si/O] = 0 \pm 0.1$.} Figure \ref{fig:cloudy} shows the summary of the single phase photoionization modeling. We use \textsc{emcee} to explore the posterior distribution \nm{over these parameters. The likelihood is the joint column-density posterior from the Voigt-profile fit, evaluated at the \rev{\textsc{Cloudy}}-predicted columns, so that the correlations between ions are retained rather than reduced to independent per-ion Gaussians (see Appendix \ref{sec:bayes} for the full procedure).} The top panel shows the 1-D marginalized posteriors for the fitted parameters. The density of the cloud is \rev{constrained to be} $\log n_{\rm H} / {\rm cm^{-3}} = \rev{-3.20 \pm 0.47}$. The upper bound of this density estimate is set by the ratio of \ion{C}{2}$/$\ion{C}{3}, and \nm{the lower bound is set by the path-length prior \rev{($\ell < 150$ kpc $\approx 2R_{\rm vir}$)}. At low densities, the cloud size becomes large, and exceeds the maximum extent of the CGM.} \rev{Combined with the measured \ion{H}{1} and carbon-ion column densities, this density gives a carbon abundance of} $\rm [C/H] = \rev{-1.15^{+0.51}_{-0.36}}$, and the marginal detection \rev{of} \ion{Si}{4} gives $\rm [\alpha/H] = \rev{-1.18^{+0.40}_{-0.33}}$. The upper limit of $\rm [N/H]<\rev{-1.33}$ is primarily set by the upper limit on \ion{N}{3}. \nm{\textsc{Cloudy} solves the temperature of this model self-consistently from the balance of photoionization heating and radiative cooling, giving $\log T / {\rm K} = \rev{4.33^{+0.12}_{-0.16}}$, which agrees to within $\rev{0.8}\sigma$ with the $\log T / {\rm K} = \rev{4.16^{+0.14}_{-0.11}}$ measured from the thermal broadening of the \rev{low-ionization-phase} lines in Section \ref{sec:absorption}.}

\nm{We note that the \ion{Si}{4} detection is marginal. Therefore, we repeat the inference with the \ion{Si}{4} detection demoted to a one-sided upper limit. The physical conditions are unaffected, with $\log n_{\rm H}/{\rm cm^{-3}}$, $\log N_{\rm H}/{\rm cm^{-2}}$, $\log T/{\rm K}$, and $\rm [C/H]$ all shifting by $<0.04$ dex, confirming that the density and total column are set by the \ion{H}{1}, \ion{C}{2}, and \ion{C}{3} rather than by silicon. The \nm{$\alpha$} abundances instead become bounds, $\rm [\alpha/H] < -0.66$ and $\rm [C/\alpha] > -0.30$ \nm{representing upper and lower bounds of the 95\% confidence intervals, respectively}. The absorber remains substantially sub-solar in $\alpha$ elements under this test, and consistent with the estimate \rev{derived from the} \ion{Si}{4} \rev{detection}.}

The bottom panel \nm{of Figure \ref{fig:cloudy}} orders all ions with sufficient signal-to-noise to set a column density \nm{constraint} by their ionization energies (with neutral \ion{H}{1} \nm{at} the far left), and the y-axis is the associated column density. The faint blue lines are individual posterior draws, enabling us to visualize which ions are constraining the model. We also plot the median model in a darker blue line. The best-fit values and upper limits are marked with open black squares with double-sided error bars and downward facing arrows with one-sided error bars, respectively. The red symbols on the right side of the figure indicate high ions which likely originate from a higher phase and cannot be explained by a single-phase PIE model. \nm{This is shown by the \ion{C}{4} and \ion{O}{6} lying above the envelope of posterior draws in light blue} (and as demonstrated previously in Figure \ref{fig:onephase}).

\subsubsection{The highly-ionized phase}
\label{sec:nonpie}

We now explore the potential of \rev{imposed-temperature} ionization equilibrium models to explain the elevated \ion{O}{6} and \ion{C}{4} absorption when compared against single phase PIE expectations. Our \rev{model of the low-ionization phase} reproduces the \ion{H}{1}, \ion{C}{3} and \ion{Si}{4} columns but predicts $\log \rev{N_{\rm CIV}}/{\rm cm^{-2}} \approx \nm{13.4}$ and $\log \rev{N_{\rm OVI}}/{\rm cm^{-2}} \approx \rev{11.7}$, \nm{respectively $0.8$ and} $\rev{2.5}$ dex below the observed \nm{$\rev{14.20^{+0.07}_{-0.06}}$ and} $\rev{14.25^{+0.04}_{-0.04}}$, confirming that \nm{neither the \ion{C}{4} nor the \ion{O}{6} arises} in the same gas. \nm{Producing the high observed columns requires gas in which the ion fractions $f($\ion{C}{4}$)$ and $f($\ion{O}{6}$)$ are both large \citep[e.g.,][]{Werk16COSHalos, McQuinnWerk18, Stern18}. We therefore use the variable-temperature grid of Section \ref{sec:pie} to find which combinations of density and temperature produce large $f($\ion{C}{4}$)$ and $f($\ion{O}{6}$)$.}

\begin{figure*}[]
\centering
\includegraphics[width=0.67\textwidth]{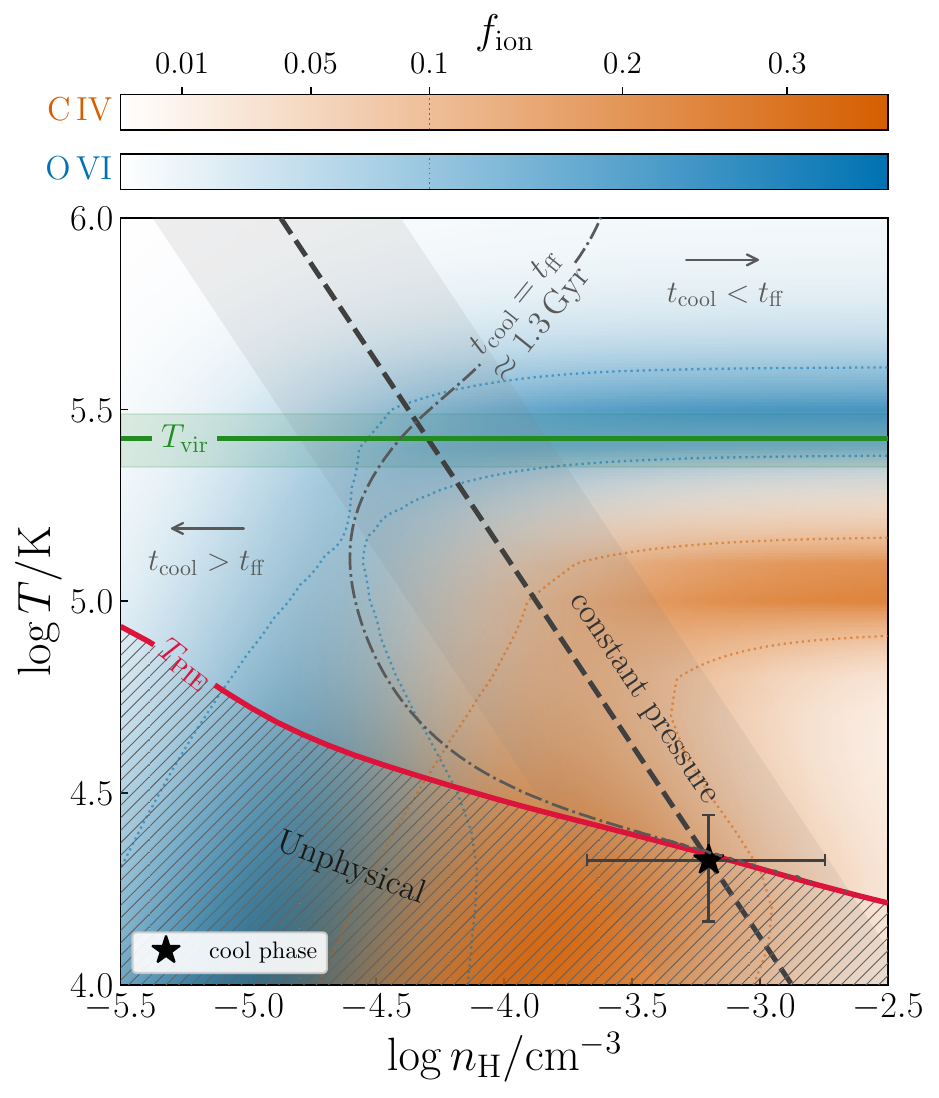}
\caption{\rr{Steady-state ion fractions $f_{\rm ion}$ of \ion{O}{6} (blue) and \ion{C}{4} (orange) as a function of density and temperature, with dotted contours at $f_{\rm ion} = 0.1$. At low temperatures both ions are photoionized and their fractions depend on density, while at higher temperatures collisional ionization dominates and the fractions form horizontal bands. The black star marks the low-ionization phase, which lies on the photoionization-equilibrium temperature $T_{\rm PIE}$ (red curve). The hatched region below this curve lies at temperatures cooler than photoionization equilibrium with the UV background allows, and is unphysical. The black dashed line and grey band show gas at the same thermal pressure as the low-ionization phase, with its $1\sigma$ uncertainty. This line reaches the virial temperature (green line and band) at $\log n_{\rm H}/{\rm cm^{-3}} \approx -4.3$, where collisional ionization dominates the \ion{O}{6} and its fraction peaks along the line at $f_{\rm ion} \approx 0.14$ (Section \ref{sec:nonpie}). The grey dash-dotted curve marks where the cooling time equals the free-fall time, $t_{\rm cool} = t_{\rm ff} \approx 1.3$ Gyr, with $t_{\rm cool} < t_{\rm ff}$ at higher densities.}}
\label{fig:cie}
\end{figure*}

In Figure \ref{fig:cie}, we plot in blue and orange colormaps, the equilibrium ion fractions of \nm{\ion{O}{6} and \ion{C}{4}}, \nm{as a function of density and temperature}. The darker regions of color cluster in two areas of the plot, the \rr{bottom of the figure}, where photoionization dominates the creation of \ion{C}{4} and \ion{O}{6}, and \rr{the horizontal bands at $\log T/{\rm K} \approx 5-5.5$}, where collisional ionization is the dominant process. We then overlay the temperature and density estimate \rev{of the low-ionization phase} and their corresponding uncertainties around the black star. In red, we also plot the PIE equilibrium temperature as a function of density, at $\rm [O/H] = -1$. The region below this line is marked with grey hashes as unphysical given that the photoionization equilibrium temperature is defined as the balance of heating and cooling functions, the former of which is \nm{driven by photoheating from} extragalactic UV background. Any part of the diagram above this line will require an additional heating source.

We also plot the virial temperature $T_{\rm vir}$ for a $\log M_\star / M_{\odot} = 8.4$ galaxy, propagating the uncertainty in stellar mass \nm{and} the stellar mass\nm{--}halo mass relation. \rev{We compute it from the halo mass given by the \citet{Kravtsov18} relation with the virial definition and $V_{\rm max}$-based temperature calibration of \citet{MallerBullock04}, which gives $\log T_{\rm vir}/{\rm K} = 5.42^{+0.07}_{-0.07}$.} For dwarf galaxies of this mass ($ \log M_\star / M_{\odot} \gtrsim 8$), $\rev{\log T_{\rm vir}/{\rm K}} \approx 5.4$ also falls within the collisional ionization dominated regime for \ion{O}{6}, as opposed to lower mass dwarf galaxies, whose virial temperatures are within the photoionization dominated regime \citep[e.g.,][]{Johnson26}. Each point in $\log T / \rm K$ \rev{versus} $\log n_{\rm H} /\rm cm^{-3}$ space has a corresponding cooling time $t_{\rm cool}$, where $t_{\rm cool} \propto T / (\Lambda_{\rm cool} - \Gamma_{\rm heat})$\rev{, with $\Lambda_{\rm cool}$ the radiative cooling rate and $\Gamma_{\rm heat}$ the photoheating rate per unit volume}. Therefore any point at $T_{\rm PIE}$ and below has no defined cooling time, as $T_{\rm PIE}$ is defined as the curve at which the heating and cooling functions are balanced. 

\nm{We first propose that the \ion{O}{6} and \ion{C}{4} are at higher densities, well into the collisional ionization dominated regime. However, the increased density results in shorter cooling times, and would therefore require a continuous supply of additional energy to sustain their respective temperatures. More generally, as shown by the orange and blue regions that are well separated throughout the figure, it is challenging to create equilibrium physical conditions in which strong \ion{O}{6} and \ion{C}{4} absorption arise from the same phase \rev{in collisional ionization equilibrium}.} \rev{The \ion{C}{4} may instead arise in a cooler component at $\log T/{\rm K} \approx 5$, in gas cooling through a range of temperatures \citep[e.g.,][]{Heckman02, Bordoloi17, McQuinnWerk18}, or in conductive interfaces and turbulent mixing layers between the cool gas and a hotter medium \citep[e.g.,][]{Borkowski90, Gnat10, Ji19, Koplitz24}.}

Given that equilibrium models of the absorption seem to require at least three phases (cool, \ion{C}{4}-bearing, and \ion{O}{6}-bearing; each requiring different temperatures), to generate \nm{sufficiently high} ion fractions as Figure \ref{fig:cie} demonstrates, we can attempt to invoke pressure equilibrium as a model for how the multiphase gas around this galaxy can coexist. \rev{Though we note that thermal pressure balance is not a general requirement; in the turbulence-supported inner CGM of low-mass galaxies it is not expected \citep[e.g.,][]{Stern21, Kakoly25, Sun26}.} \rev{The low-ionization phase itself has $b_{\rm NT} = 21\,\rm km\,s^{-1}$, larger than the $15\,\rm km\,s^{-1}$ thermal width of hydrogen at $\log T/{\rm K} \approx 4.2$, so its non-thermal pressure is comparable to its thermal pressure.} With a diagonal \nm{dashed} line (with grey band indicating the uncertainty) in Figure \ref{fig:cie}, we plot the line of pressure equilibrium with the \rev{low-ionization phase}. \nm{This line crosses the regions of high $f($\ion{C}{4}$)$ and $f($\ion{O}{6}$)$ only at $\log T/\rm K \gtrsim 5$, well above the photoionization-equilibrium locus. At the densities the pressure constraint enforces, the UV background alone cannot supply the ionization, and so \ion{C}{4}- and \ion{O}{6}-bearing gas in pressure equilibrium with the \rev{low-ionization phase} cannot be primarily photoionized. \rev{Therefore, gas in thermal pressure equilibrium with the cool phase must therefore be dominated by collisional ionization, at a density greater than that of photoionized gas with similar degrees of ionization, although lower than the density measured for the photoionized component seen in the low ions.}}

\nm{In Figure \ref{fig:cie}, in the dash-dotted line, we also plot the curve in $\log T / \rm K$ \rev{versus} $\log n_{\rm H} /\rm cm^{-3}$ space at which the free fall time ($t_{\rm  ff}$) of the galaxy equals the cooling time ($t_{\rm cool}$), at $\sim 1.3$ Gyr. Taking the line-of-sight velocity of the absorber at face value gives a travel time from the galaxy of $t_{\rm travel} = d_{\rm proj} / v_{\rm LOS} \approx 1.7$ Gyr, comparable to both $t_{\rm cool}$ and $t_{\rm ff}$ at this temperature and pressure. Gas heated to these conditions therefore neither cools away nor falls back on a timescale short compared to its transit, and can persist as a distinct phase in rough pressure equilibrium with the cool gas.} \rev{Gas at densities where $t_{\rm cool} < t_{\rm ff}$ would not have virialized in the first place \citep{DekelBirnboim06}. The line widths are consistent with gas at this temperature: $b_{\rm tot} = 24.6\,\rm km\,s^{-1}$ for \ion{O}{6} against a thermal width of $18\,\rm km\,s^{-1}$ at $\log T/{\rm K} = 5.5$ leaves a non-thermal width of $17\,\rm km\,s^{-1}$, and the widths of \ion{O}{6} and \ion{C}{4} set upper limits of $\log T/{\rm K} < 5.8$ and $< 5.6$ on their temperatures \citep[following][]{Chen23, Qu26}.}

\nm{We can estimate the total path length of the \ion{O}{6}-bearing gas by selecting the density-temperature combination that maximizes $f_{\rm ion}$ along the line of equal pressure with the \rev{low-ionization phase}. Assuming the same metallicity as the \rev{low-ionization phase} as well, we can estimate the total length scale of the cloud given the density at pressure equilibrium ($\log n_{\rm H}/{\rm cm^{-3}} \sim \rev{-4.3}$) and the \ion{O}{6} ion fraction at that position ($f_{\rm ion} \approx \rev{0.14}$).}

\begin{equation}
    \frac{\rev{\ell_{\rm OVI}}}{\rev{260}\, \rm kpc} \;\simeq\;
  \left(\frac{N_{\rm O\,VI}}{10^{\rev{14.25}}\,{\rm cm^{-2}}}\right)
  \left(\frac{\rev{0.066}}{Z/Z_\odot}\right)
\label{eq:O6_L}
\end{equation}

\nm{At the observed \ion{O}{6} column and the \rev{metallicity of the low-ionization phase}, this phase would extend over $\gtrsim \, \rev{260} \, \rm kpc$, unrealistic in size. Accommodating the \ion{O}{6} within $2R_{\rm vir}$ instead requires a metallicity $Z \gtrsim \rev{0.11}\,Z_\odot$, roughly twice the value \rev{in the low-ionization phase}. A similar calculation for the \ion{C}{4} gives an expected length scale of $\gtrsim \, \rev{80} \, \rm kpc$, still unrealistically large ($2R_{\rm vir} \approx 150 \, \rm kpc$.} 

\rev{We can also compute the total metal mass of this potential volume-filling \ion{O}{6} phase \citep[e.g.,][]{Faerman17, Voit19, Faerman20}. We estimate the total oxygen mass of the cloud as
$M_{\rm O} \approx ({\rm O/H})_\odot\,(Z/Z_\odot) m_{\rm O} n_{\rm H}\,\ell^3_{\rm OVI}$, 
giving $\log M_{\rm O}/{\rm M_\odot} \approx 6.8$, which matches the oxygen produced by the galaxy for an IMF-normalized oxygen yield of $0.015\,{\rm M_\odot}$ per solar mass of star formation \citep{Peeples2014} and a stellar mass return fraction of $0.4$. Though we note the large uncertainties in the oxygen yield (see \citet{Nomoto06} and \citet{Vincenzo16}) as well as potential early enrichment in the IGM (see the end of \ref{sec:abundances} for details). We can reduce the metal mass and length scale by increasing the density (and metallicity) to reproduce the observed \ion{O}{6} column, converging on the previously described high-density solution which requires additional heating, as is also inferred for the \ion{O}{6}-bearing gas around $L_\star$ galaxies \citep[e.g.,][]{MathewsProchaska17, McQuinnWerk18}. The covering fraction of strong \ion{O}{6} absorbers ($\log N_{\rm OVI}/{\rm cm^{-2}} > 14$) at $1 < d_{\rm proj}/R_{\rm vir} < 2$ in CUBS Dwarfs is low \citep[$\kappa = 0.06^{+0.07}_{-0.02}$;][]{Mishra24}, so a volume-filling phase may still explain the weaker \ion{O}{6} absorbers and/or  at $d_{\rm proj}<1 R_{\rm vir}$, while the strongest systems in the outer CGM likely require an additional source. The \ion{O}{6} line is also narrower than expected for gas moving in the halo potential, with $b_{\rm tot} = 24.6^{+3.0}_{-1.9}\,\rm km\,s^{-1}$ against the virial velocity $v_{\rm vir} \approx 60\,\rm km\,s^{-1}$.}

\rev{The \ion{O}{6} fraction at the pressure-equilibrium density could also be raised by a local source of soft X-ray photons with energy near the $113.9$ eV ionization potential of \ion{O}{5} \citep[e.g.,][]{Cantalupo10, Werk16COSHalos, UptonSanderbeck18}. In order to produce significant changes in our conclusions, such a source would need to roughly equal or exceed the UV background at the location of the absorbing gas. We find that a blackbody at the position of the galaxy matches the \citet{FaucherGiguere20} background near this energy (and is also comparable to the stellar population of the best-fit \textsc{bagpipes} model)  at $d_{\rm proj} = 93$ kpc for a bolometric luminosity of $\log L/{\rm erg\,s^{-1}} = 41.7$, assuming the most favorable temperature of $\log T/{\rm K} = 5.5$, at which the spectrum peaks at $113.9$ eV. In future work, we will simultaneously model additional soft X-ray alongside the UV background in \textsc{Cloudy} \citep[e.g.,][]{Werk16COSHalos} to derive more detailed constraints.
}

\nm{Therefore, both Section \ref{sec:onephase} and Section \ref{sec:nonpie} demonstrate that simple equilibrium models for high ionization state absorption struggle to recreate the observed absorption characteristics of CGM gas associated with this dwarf galaxy. In particular, while the \ion{O}{6} is most plausibly explained by a warm, collisionally ionized phase near the virial temperature of the dwarf galaxy halo\rev{, either requiring very large cloud sizes and metal masses in a volume filling component, or higher densities, resulting in a short cooling time, which will require regular heating and also lead to higher thermal pressure than inferred for the \rev{low-ionization phase}. Alternatively, the higher density collisionally dominated \ion{O}{6} phase can avoid the need for continuous heating via additional nearby soft X-ray source(s).}}

\section{Discussion}
\label{sec:discussion}

\nm{We briefly review how chemical enrichment traces the baryon cycle in Section \ref{sec:chemicals}, followed by the inferred relative abundances for this system in Section \ref{sec:abundances}, and concluding with a comparison to other measurements of CGM abundances in Section \ref{sec:previous}.}

\subsection{Chemical enrichment and nucleosynthetic origins}
\label{sec:chemicals}

\rev{The relative abundances of carbon, nitrogen, and the $\alpha$ elements in absorption enable us to infer the stellar populations that enriched the gas and the timescale of this enrichment.} \nm{The chemical enrichment properties of gas within galaxies are expected to trace the star formation history of these systems. Star formation pollutes the surrounding gas with metals, some of which are ejected into the CGM via feedback \citep[e.g.,][]{Muratov17, AnglesAlcazar17}. Moreover, metal production is not homogeneous within galaxies spatially nor temporally, creating different amounts of metals and in different ratios. The abundances of elements within a galaxy, when grouped by their nucleosynthetic origins (e.g., oxygen, silicon, magnesium as $\alpha$-elements, or iron, nickel, copper as ``iron-peak'' elements), can be used to demonstrate the chemical evolution of galaxies over time (e.g., \citealp{Tinsley79, Kobayashi20}; for a review, see \citealp{McWilliam97}). In stars, the chemistry of their atmospheres is a probe of the interstellar medium of the galaxy at the time of the stars' formation, and so a census of the chemical properties of stars has been used to trace the history of stellar populations within galaxies \citep[e.g.,][]{Wallerstein62, Freeman02, Venn04, Tolstoy09}. The chemistry of the ISM has been used to trace similar information. In the case of dwarf galaxies, ISM chemistry measurements have shown that their gas properties indicate chemically \nm{immature and low-metallicity} gas \citep[e.g.,][]{Tremonti2004, Berg12, AndrewsMartini13}. More recent work, however, has shown that such inferences can depend on the other properties of the galaxies, and that galaxies with more extreme properties (e.g., extreme emission line galaxies, EELGs) can show greater variance in chemical enrichment \citep{Berg21EELG}, indicating that the evolutionary pathway of a galaxy leaves a measurable imprint on its chemistry.}

\subsection{Relative abundances}
\label{sec:abundances}

The photoionization model \rev{of the low-ionization phase} from \rev{Appendix} \ref{sec:bayes} provides constraints on the abundances of carbon (via \ion{C}{2}, \nm{\ion{C}{3}}), nitrogen (via \ion{N}{2}, \ion{N}{3}), and silicon (\ion{Si}{2}, \ion{Si}{4}). In order to compare to other dwarf galaxy abundance measurements, as well as ISM measurements, we use the silicon detections as a proxy for the abundance of $\alpha$ elements. We do this by fixing the $\rm [Si/O] = 0 \pm 0.1$, with the allowed scatter in the ratio based on theoretical estimates of the scatter based on their \nm{respective} nucleosynthetic origins. The detection in \ion{Si}{4} provides the \nm{constraint} on the $\alpha$ abundance, with weak additional constraints from \ion{Si}{2}. \ion{O}{4} is also an $\alpha$ element absorption detection, but the ionization energy of this transition is closer to the high ions (\ion{C}{4} and \ion{O}{6}), so we do not model it with the \rev{low-ionization phase}. The detections in \ion{C}{3} and upper limit in \ion{N}{3} provide constraints on the carbon and nitrogen abundances, respectively.

\begin{figure*}[]
\centering
\includegraphics[width=0.70\textwidth]{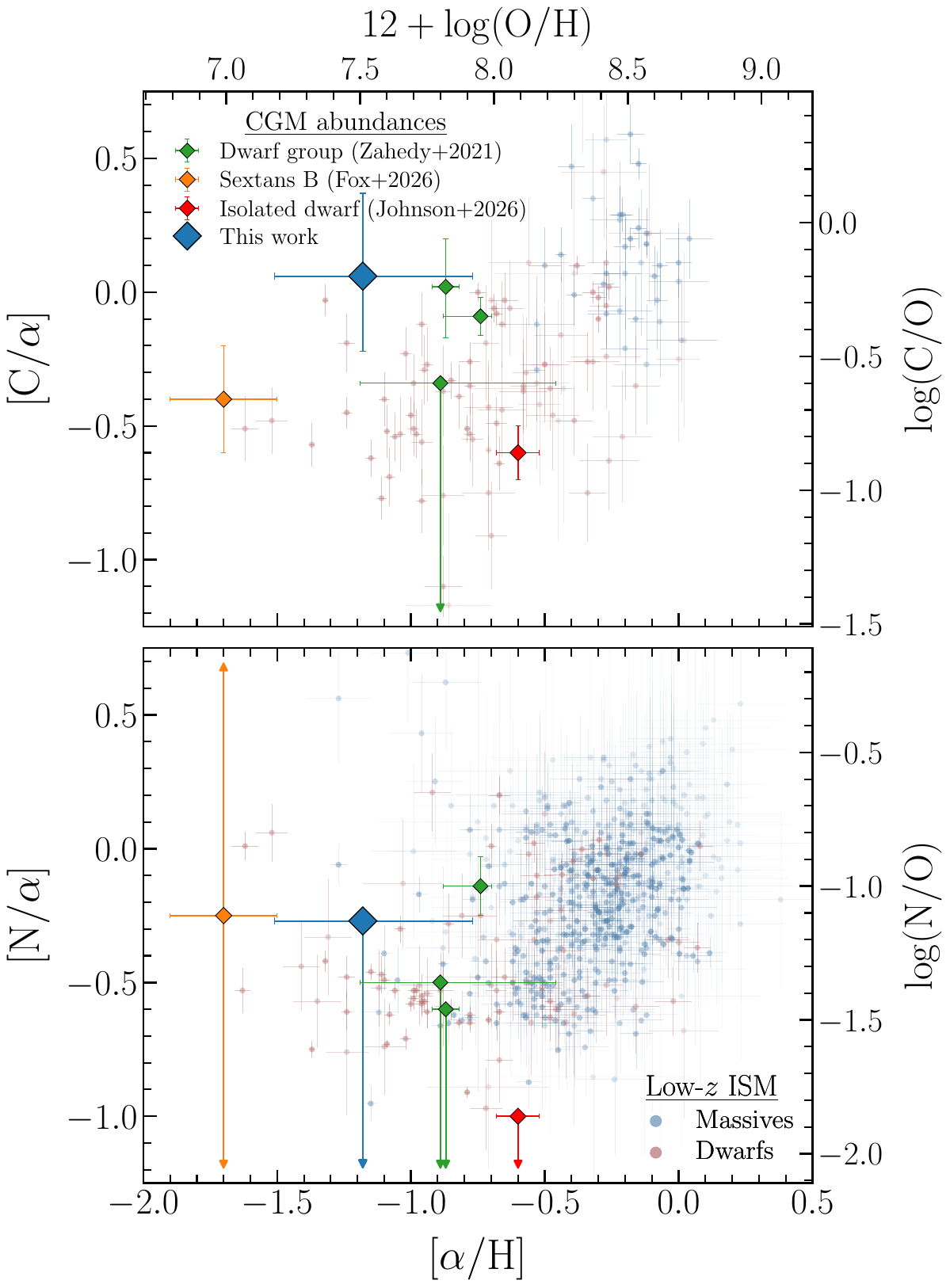}
\caption{We plot the three known relative abundance measurements for the CGM of dwarf galaxies in green \citep{Zahedy21CUBSIII}, red \nm{\citep{Johnson26}}, and orange \nm{\citep{Fox26}}. Alongside the CGM measurements we plot direct $T_e$ measurements of relative abundances of the ISM \nm{for} both dwarf galaxies \nm{(light red)} and more massive \nm{systems (light blue)}. \nm{The ISM sample comprises 696 $\rm [N/\alpha]$ and 119 $\rm [C/\alpha]$ measurements of individual \ion{H}{2} regions in the Milky Way \citep{ArellanoCordova20}, spiral disks \citep{Zurita21,Brazzini24,Esteban09,Esteban20, Toribio16,Skillman20,Garnett99}, and dwarf and irregular galaxies including the Magellanic Clouds \citep{Berg16,Berg19CNO,ArellanoCordova25,IzotovThuan99,Senchyna17,PenaGuerrero17, Esteban14,LopezSanchez07,PeimbertPeimbertRuiz05,Aver22,Toribio17}. Carbon is available only for the subset of these studies with a \ion{C}{2} $\lambda4267$ recombination line or a UV \ion{C}{3}] detection, which is why the $\rm [C/\alpha]$ panel is sparser than the $\rm [N/\alpha]$ panel.} The ISM $\alpha$ abundances are computed from oxygen emission lines, while the CGM $\alpha$ abundances are measured from magnesium \citep{Zahedy21CUBSIII}, oxygen \nm{\citep{Johnson26}}, and silicon \citep[this work and][]{Fox26}. We find that the $\rm [\alpha/H]$ values of all four points, including this work, are consistent with metal enrichment similar to that of the ISM of dwarf galaxies or slightly below\nm{, suggesting largely similar oxygen enrichment with potential dilution from pristine gas from the IGM. The $\rm [N/\alpha]$ and $\rm [C/\alpha]$ abundances, however, show a wide range of patterns}, \nm{with this work consistent with the ISM trend in $\rm [C/\alpha]$, and the galaxy from \citet{Johnson26} having low $\rm [N/\alpha]$.} }
\label{fig:nc_ch}
\end{figure*}

Figure \ref{fig:nc_ch} shows the relative abundance measurements for this system (in blue), alongside the relative \nm{abundance} measurements from \cite{Zahedy21CUBSIII} (green), \cite{Johnson26} (red), and \cite{Fox26} (orange). In the background, we show the electron temperature $T_e$-based relative abundance measurements for the ISM of dwarf \nm{(light red)} and massive \nm{(light blue)} galaxies. \nm{These ISM measurements trace out the regimes in which carbon and nitrogen are produced. Carbon is a primary element, so at low metallicity its abundance tracks that of the $\alpha$ elements and $\rm [C/\alpha]$ is roughly flat at $\approx -0.45$ \citep{Berg16, Berg19CNO}. Above $12+\log({\rm O/H}) \approx 8.0$ the ratio rises as the carbon yield of massive stars grows with metallicity \citep{Henry00}, with a further contribution from low-mass AGB stars \citep{Kobayashi20}. Nitrogen instead sits on a plateau at $\rm [N/\alpha] \approx -0.6$ \citep{Berg19CNO}, well above the expected yields of core-collapse supernovae at this metallicity \citep[e.g.,][]{WoosleyWeaver95, Timmes95, Nomoto06}. The plateau therefore requires a source of primary nitrogen, generally attributed in the dwarf ISM \nm{to} intermediate-mass AGB stars \citep{Henry00, Kobayashi20}. At higher metallicity secondary production takes over and $\rm [N/\alpha]$ rises \citep{Henry00}.} The $\rm [\alpha/H]$ abundance of \rev{the absorbing gas at 93 kpc} is broadly consistent with the ISM expectations for dwarf galaxies \citep[e.g.,][]{Berg12, AndrewsMartini13}.

\nm{The $\rm [C/\alpha]$ estimate for \nm{the photoionized cool CGM} of this dwarf is consistent with the expectation from the ISM enrichment trend, as shown in the top panel of Figure \ref{fig:nc_ch}.} However, we caution that the $\rm [C/\alpha]$ relation \nm{has a higher intrinsic dispersion} than the equivalent relation for nitrogen (bottom panel of Figure \ref{fig:nc_ch}), and experiences different systematics depending on whether the abundance was measured using collisionally excited lines versus recombination lines \citep[e.g.,][]{GarciaRojasEsteban07, PeimbertPeimbert17, Berg16}. The $\rm [N/\alpha]$ limit is not very constraining for this system due to the relative weakness of the \ion{N}{3} that sets the limit, but is ultimately consistent with ISM expectations.

\rev{We briefly explore the possibility that the metal absorption originates in a different galaxy than the dwarf. Simulations have shown that gas in the nearby IGM can potentially contribute a non-negligible fraction of \ion{O}{6} absorption commonly attributed to the CGM \citep[e.g.,][]{Ho21, Bromberg25}. However, we note that this system was selected as one of only two strong \ion{O}{6} absorbers ($\log N_{\rm OVI}/{\rm cm^{-2}} > 14$) detected at $1 < d_{\rm proj}/R_{\rm vir} < 2$ in CUBS Dwarfs, and the accompanying intermediate-ion absorption (e.g., \ion{C}{3}, \ion{Si}{4}, \ion{C}{4}) is rarer still, as such absorption around the CUBS Dwarfs galaxies is otherwise largely confined to the inner CGM \citep{Mishra24}. CUBS Dwarfs also detects no \ion{O}{6} at $d_{\rm proj}/R_{\rm vir} > 2$, so it is unlikely that our sightline at $d_{\rm proj}/R_{\rm vir} \approx 1.2$ contains significant absorption from beyond $2\,R_{\rm vir}$ along the line of sight. Moreover, the local environment of this dwarf is isolated, with no neighbors of $\log M_\star/{\rm M_\odot} > 9$ within 500 kpc and $500\,\rm km\,s^{-1}$ and the nearest $\sim L_\star$ galaxy at 507 kpc, and strong \ion{O}{6} absorption beyond $2\,R_{\rm vir}$ is uncommon even around star-forming $L_\star$ galaxies \citep[e.g.,][]{Qu24CUBSVII}. The $\rm [N/\alpha] < -0.27$ ($2\sigma$) limit is also consistent with enrichment by a dwarf galaxy, whereas \ion{H}{2} regions in massive galaxies at near-solar oxygen abundance generally have $\rm [N/\alpha] \gtrsim -0.3$ (Figure \ref{fig:nc_ch}).}

\subsection{Comparison with previous dwarf CGM abundance measurements}
\label{sec:previous}
The three prior dwarf CGM measurements, together with the broader sample of CGM absorbers, span a wide range of relative abundances \nm{and metallicities}. In a sample of Lyman Limit Systems (LLS) spanning a wide variety of galactic environments, CUBS III \citep{Zahedy21CUBSIII} constrained $\rm [C/\alpha]$, $\rm [N/\alpha]$, and $\rm [Fe/\alpha]$ in roughly half of their components and found $\rm [Fe/\alpha]$ ranging from $-0.50\pm0.07$ to $+0.55$ and $\rm [C/\alpha]$ from $-0.14$ to $+0.66$. One of the three dwarf CGM measurements, also in CUBS III, found iron-enhanced gas ($\rm [Fe/\alpha]=+0.26\pm0.15$ and $+0.38\pm0.05$ in two distinct absorbers) at $\rm [\alpha/H]\approx-0.8$ in an interacting dwarf pair with $\log M_\star/M_\odot<8.2$ at $z=0.36$, \nm{suggesting the stripping of ISM gas which was previously enriched by Type Ia supernovae}. \citet{Johnson26} measured $\rm [O/H]=-0.6$ in the inner CGM ($d_{\rm proj} / R_{\rm vir} \approx 0.5$) of an isolated dwarf of $M_\star\approx5\times10^{7}\,M_\odot$ at $z=0.57$, together with $\rm [C/O]=-0.6$ and $\rm [N/O]<-1.0$. The measured nitrogen abundance is below the level expected for the dwarf's ISM, but is consistent with core-collapse supernova ejecta, suggesting that supernova-enriched gas was ejected from the dwarf without mixing with the more nitrogen-enriched ISM. \citet{Fox26} \nm{measured} $\rm [Si/H]=-1.7\pm0.2$ and $\rm [C/H]=-2.1\pm0.2$ at a projected distance of 4 kpc from the Local Group dwarf irregular Sextans~B, among the lowest gas-phase abundances measured anywhere in the Local Group. \nm{When compared to the abundance measurement in this work, we find that the overall metallicity of dwarfs $\rm [\alpha/H]$ spans nearly 2 dex, indicating a highly inhomogeneous CGM. Moreover, the spatial inhomogeneity is demonstrated when comparing the $\rm [\alpha/H] = -1.7\pm0.2$ of Sextans B, at a projected distance of $\approx 4$ kpc, against this work, with a higher metallicity, at $\rev{93}$ kpc in projected distance. Relative abundances also show a large scatter in both $\rm [N/\alpha]$ and $\rm [C/\alpha]$, with these differences potentially owing to different chemical and physical origins of the gas. We note that all measurements of $\rm [C/\alpha]$ are above the relative abundances of $\rm [N/\alpha]$ when comparing their relative positions with respect to the primary/secondary trends of each element.}

\section{Summary and Conclusions}
\label{sec:summary}

We presented a detailed study of the physical conditions and multi-elemental abundances of the multiphase, enriched circumgalactic medium (CGM) of an isolated, star-forming field dwarf galaxy at $z=0.5717$ with a stellar mass of $\log M_\star/M_\odot = 8.4\pm0.1$, probed by a background quasar sightline at a projected distance of 93 kpc, beyond its virial radius. The dwarf exhibits a star-formation rate $\approx0.5$ dex above the star-forming main sequence, and deep, highly complete redshift surveys place it in an isolated environment, with the nearest $\sim L_\star$ galaxy at \rev{507} kpc. Combining far-ultraviolet spectroscopy from the Cosmic Ultraviolet Baryon Survey (CUBS) with MUSE+Magellan spectroscopy and \textit{HST} imaging, we characterized the galaxy properties, the associated absorption, and modeled the ionization and chemical composition of the gas. We found that:

\begin{itemize}
    \item The CGM of the dwarf is detected in neutral hydrogen \ion{H}{1} absorption and in intermediate ionization state metal ions \nm{(\ion{C}{3} and \ion{Si}{4}), together with kinematically aligned but more highly-ionized \ion{C}{4}, \ion{O}{4} and \ion{O}{6}. Low and intermediate ions (\ion{C}{2}, \ion{Si}{2}, \ion{N}{2}, \ion{N}{3}) are undetected} and set informative upper limits (see Figure \ref{fig:absorption} and Table \ref{tab:voigt}). 
    
    \item No single-phase photoionization-equilibrium (PIE) model can simultaneously reproduce the observed columns. \nm{Producing the \ion{H}{1} and \ion{O}{6} in the same gas requires a path length larger than $2R_{\rm vir} = 150$ kpc, the maximum extent of the CGM for galaxies of this mass, and the \ion{C}{4} likewise cannot be fully accommodated in the cool, \ion{H}{1}-bearing phase (see Figure \ref{fig:onephase}).}

    \item A single cool, photoionized phase ($\log n_{\rm H}/{\rm cm^{-3}}=\rev{-3.20\pm0.47}$, $\log T/{\rm K}\approx\nm{4.3}$) reproduces the \ion{H}{1}, \ion{C}{3}, and \ion{Si}{4} at sub-solar abundances of $\rm [C/H]=\rev{-1.15^{+0.51}_{-0.36}}$ and $\rm [\alpha/H]=\rev{-1.18^{+0.40}_{-0.33}}$ (see Figure \ref{fig:cloudy}).

    \item \rev{The \ion{C}{4} and \ion{O}{6} absorption require separate, more highly-ionized phases, and no simple equilibrium model reproduces their column densities. The \ion{O}{6} is best explained by warm ($\log T/{\rm K} \approx 5.5$), collisionally ionized gas near the virial temperature of the dwarf, with the \ion{C}{4} likely in a cooler ($\log T/{\rm K} \approx 5$) component. In pressure equilibrium with the low-ionization phase, the \ion{O}{6}-bearing gas would extend over $\gtrsim 260$ kpc and contain an oxygen mass comparable to the total produced by the galaxy, unless exposed local soft X-ray radiation field; the alternative is a denser phase that requires continuous heating.}

    \item The multi-elemental abundances place this system among only four dwarf-galaxy CGM measurements to date \citep[this work;][]{Zahedy21CUBSIII, Johnson26, Fox26}. Its $\rm [\alpha/H]$ is consistent with, or slightly below, the ISM of dwarfs of comparable mass, while the four systems span a wide range of $\rm [C/\alpha]$ and $\rm [N/\alpha]$. \nm{The $\rm [C/\alpha]$ of this dwarf is consistent with the enrichment trend seen in the ISM.}
\end{itemize}

These results demonstrate that the enriched gas beyond the virial radius of this dwarf is genuinely multiphase and cannot be described by a single photoionized cloud: the \ion{H}{1} and intermediate ions trace a cool, sub-solar, photoionized phase, while the \ion{O}{6} and \ion{C}{4} \nm{trace a separate, more highly-ionized phase}. This is consistent with the picture in which star-forming dwarfs deposit a large fraction of their metals into a highly-ionized phase extending to and beyond $R_{\rm vir}$ \citep[e.g.,][]{Mishra24}, but shows that the detailed phase structure and chemical composition of that gas varies widely. Larger samples of dwarf galaxies with the multi-ion, high-quality absorption and deep galaxy data \nm{like that} assembled here will be needed to fully understand their multiphase structure and chemical evolution at $z<1$.

\section*{Acknowledgments}

This paper includes data gathered with the 6.5 meter Magellan Telescopes located at Las Campanas Observatory, Chile, as well as ESO Telescopes at the Paranal Observatory, Chile under program 1197 ID 0104.A-0147(A). 
The space-based observations were made under the HST-GO-15163, HST-GO-17517, and HST-GO-17815 programs with the NASA/ESA Hubble Space Telescope under programs obtained from the Space Telescope Science Institute, which is operated by the Association of Universities for Research in Astronomy, Inc., under NASA contract NAS 5–26555. \rr{The HST data presented in this article were obtained from the Mikulski Archive for Space Telescopes (MAST) at the Space Telescope Science Institute. The specific observations analyzed can be accessed via \dataset[DOI: 10.17909/pdm3-9p48]{https://doi.org/10.17909/pdm3-9p48}.}

N.M. and S.D.J. acknowledge support from HST-GO-17517.013-A.
G.C.R. acknowledges the support from Grant 63667 from the John Templeton Foundation. Any opinions, findings, and conclusions or recommendations expressed in this material are those of the authors and do not necessarily reflect the views of the John Templeton Foundation. 
S.K. and H.W.C. acknowledge partial support from HST-GO-17517.001A and from NASA ADAP 80NSSC23K0479.
C.A.F.G. was supported by NSF through grants AST-2108230, AST-2307327 and AST-2606015; by NASA through grants 80NSSC22k0809, 80NSSC22K1124 and 80NSSC24K1224; by STScI through grant JWST-AR-03252.001-A.
J.S., S.D.J, and C.A.F.G, were supported by the Binational Science Foundation through grant \#2024262.
M.C.C. is supported by the Brinson Foundation through the Brinson Prize Fellowship Program. S.C. gratefully acknowledges support from the European Research Council (ERC) under the European Union's Horizon 2020 Research and Innovation program grant agreement No 864361.
Z.Q.L. ackowledges partial support from NASA NNH24ZDA001N-FINESST.

The analysis in this work was aided by the following free python software packages: \texttt{NumPy} \citep{numpy}, \texttt{SciPy} \citep{scipy}, \texttt{Matplotlib} \citep{matplotlib}, 
\texttt{emcee}
\citep[][]{ForemanMackey13},
\texttt{Astropy} \citep{Astropy13, Astropy18, Astropy22}, \texttt{bagpipes} \citep[][]{Carnall18BAGPIPES}, and \texttt{scikit-learn} \citep{sklearn}, the last of which was used to model the joint column-density likelihood with a Gaussian mixture model. This research has made use of NASA's Astrophysics Data System Bibliographic Services.

\rev{We used Claude (Anthropic), to assist in writing/debugging analysis and plotting code, to check numerical calculations, and to suggest minor language revisions to improve readability. The authors verified all code and results, and all scientific analyses and interpretations are our own.}

\appendix

\section{\nm{Likelihood and inference}}
\label{sec:bayes}

We infer the gas density, total column, metallicity, and relative abundances (via scaling factors) by comparing the \rev{\textsc{Cloudy}}-predicted ion column densities to the absorption-line measurements following a Bayesian approach. Rather than assume the measured columns are independent and Gaussian\nm{, i.e.,} a product of one-dimensional per-ion terms \citep[e.g.,][]{Zahedy19COSLRG, Zahedy21CUBSIII}\nm{,} we take the likelihood of a model to be the value of the full joint column-density posterior from the Voigt-profile fit, evaluated at the \rev{\textsc{Cloudy}}-predicted columns. To carry the full information content of the Voigt-profile fit into our Bayesian model, we build an approximation of the joint posterior distribution from the Voigt profile model parameters MCMC chains rather than reducing each ion to an independent Gaussian. To do this we take the column-density samples to $\log N\nm{/{\rm cm^{-2}}}$, and fit the joint distribution with a Gaussian mixture model (GMM), which represents the full posterior distribution as a sum of \nm{$K$} multi-dimensional Gaussian distributions. The measured joint posterior over the ion column densities from the Voigt-profile
fit is represented by a $K$-component Gaussian mixture model,
\begin{equation}
  \mathcal{G}(\boldsymbol{y}) \;=\; \sum_{k=1}^{K} w_k\,
  \frac{\exp\!\left[-\tfrac{1}{2}\,(\boldsymbol{y}-\boldsymbol{\mu}_k)^{\!\top}
        \boldsymbol{\Sigma}_k^{-1}(\boldsymbol{y}-\boldsymbol{\mu}_k)\right]}
       {(2\pi)^{D/2}\,\lvert\boldsymbol{\Sigma}_k\rvert^{1/2}}
\label{eq:gmm}
\end{equation}
where $\boldsymbol{y}=(y_1,\dots,y_D)$ with $y_i=\log N_{\mathrm{ion}}\nm{/{\rm cm^{-2}}}$, and the
weights $w_k$, means $\boldsymbol{\mu}_k$, and covariances $\boldsymbol{\Sigma}_k$, and $\sum_{k=1}^{K} w_k = 1$ are fit to the Voigt profile posterior samples. The off-diagonal terms of $\boldsymbol{\Sigma}_k$ retain the correlations between ions, and the sum over components captures non-Gaussian shape. Our Gaussian mixture model sets $K=20$, and we verified that this is sufficient to fully model the posterior distribution. Ions that are only marginally detected are treated as one-sided limits where the likelihood is unaffected by the limit if the value of the predicted column density is less than the median column density from the posterior, $\tilde{y}_i$,
\begin{equation}
  \bar{y}_i^{\,\mathrm{c}} =
  \begin{cases}
    \max(\bar{y}_i,\,\tilde{y}_i), & i\in\mathcal{U},\\[2pt]
    \bar{y}_i, & \text{otherwise},
  \end{cases}
  \label{eq:clamp}
\end{equation}
where $\bar{y}_i=\log\bar{N}_{\mathrm{ion}}\nm{/{\rm cm^{-2}}}$ is the \rev{\textsc{Cloudy}}-predicted column density. The likelihood is then
\begin{equation}
  \mathcal{L}(\boldsymbol{\theta}) \;\propto\;
  \mathcal{G}\!\left(\bar{\boldsymbol{y}}^{\,\mathrm{c}}(\boldsymbol{\theta})\right),
  \label{eq:like}
\end{equation}
with $\bar{\boldsymbol{y}}^{\,\mathrm{c}}$ the predictions clamped as in Eq.~\eqref{eq:clamp}. For a single component ($K=1$) with diagonal $\boldsymbol{\Sigma}$, $\mathcal{G}$ reduces to $\prod_{i}\exp[-\tfrac{1}{2}((y_i-\bar{y}_i)/\sigma_i)^2]$, recovering the standard product of independent per-ion Gaussians. \nm{As a prior, we require the path length of the cloud to be less than the same $2R_{\rm vir}$ bound used in Section \ref{sec:pie}.}

\bibliographystyle{aasjournal}
\bibliography{refs}

\end{document}